\documentclass[%
 aip,
reprint,%
]{revtex4-1}

\usepackage{graphicx}
\usepackage{dcolumn}
\usepackage{bm}
\usepackage[utf8]{inputenc}
\usepackage[T1]{fontenc}
\usepackage{newtxtext,newtxmath}
\usepackage{etoolbox}

\preprint{AIP/123-QED}

\makeatletter
\def\@email#1#2{%
 \endgroup
 \patchcmd{\titleblock@produce}
  {\frontmatter@RRAPformat}
  {\frontmatter@RRAPformat{\produce@RRAP{*#1\href{mailto:#2}{#2}}}\frontmatter@RRAPformat}
  {}{}
}%
\makeatother
\begin{document}

\title{Kinetic Models of Nearly Force-Free Current Sheets}

\author{I. Y. Vasko}%
\email{Ivan.Vasko@UTDallas.edu} 
\affiliation{William B. Hanson Center for Space Sciences, University of Texas at Dallas, TX, USA}
\affiliation{Department of Physics, University of Texas at Dallas, TX, USA}

\author{K. Youngjohn}
\affiliation{William B. Hanson Center for Space Sciences, University of Texas at Dallas, TX, USA}
\affiliation{Department of Physics, University of Texas at Dallas, TX, USA}

\author{Z.I. Shaikh}
\affiliation{Northumbria University, Newcastle Upon Tyne, UK}

\author{Vl.V. Kocharovsky}
\affiliation{Institute of Applied Physics of Russian Academy of Sciences, Nizhnii Novgorod, Russia}



\date{\today}

\begin{abstract}
Spacecraft observations have shown that kinetic-scale current sheets (CSs) are ubiquitous in solar wind turbulence. These CSs are locally planar and typically nearly force-free: the magnetic field rotates across the CS through a finite shear angle while maintaining an approximately constant magnitude. Despite their prevalence, kinetic models capable of adequately describing these structures are still lacking. In this paper, we develop kinetic equilibrium models of nearly force-free CSs over a broad range of magnetic shear angles and plasma beta values. The ion distribution functions depend on the integrals of particle motion and feature counter-streaming ion populations, while electrons are assumed to have a cold Maxwellian distribution. The resulting CSs exhibit only weak variations in magnetic field magnitude, with the relative variation increasing with plasma beta. Their thicknesses are comparable to the ion thermal gyroradius and ion inertial length and tend to increase, when expressed in units of the ion inertial length, with increasing beta. These properties are consistent with recent spacecraft observations and demonstrate that the developed models capture several key characteristics of kinetic-scale CSs observed in solar wind turbulence, providing a framework for studying such structures in plasma turbulence and other plasma environments.
\end{abstract}




\maketitle

%

\section{\label{sec:intro}Introduction}

Current sheets (CSs), which are layers of intense electric current, are fundamental structures in the dynamics of space and astrophysical plasmas \citep{Syrovatskii81,Parker94:book,Schindler10:book}. They provide a means for storing magnetic energy and its subsequent explosive release, leading to the conversion of magnetic energy into plasma flows and thermal energy. Well-known macroscopic manifestations of CS dynamics include magnetospheric substorms \citep{Zelenyi11:ppr,Petrukovich2015SSRv,Sitnov19:ssr}, as well as solar flares and coronal mass ejections in the solar corona \citep{Low87:apj,Shibata99,Kumar24:apj}. Spacecraft observations have revealed that CSs are also abundant in the solar wind, from the near-Sun regions \citep{Lotekar2022ApJ,Zhang26:apj,Albert26:arxiv}, through Earth's orbit \citep{Vasquez2007JGRA,Podesta2017JGRA,Vasko2021ApJ,Vasko2022ApJ}, and beyond \citep{Artemyev18:apj,Vasko2024JGRA,Zhang25:jgr}. There is strong evidence that these CSs are generated by the turbulence cascade \citep{Greco2009ApJ,Greco16:apj,Zhndankin12:prl,Vasko2022ApJ,Shaikh26:pop,Shaikh2026ApJL} and can be associated with plasma heating \citep{Pulupa14:apj,Enzl14:apj,Mistry17:jgr,eriksson2022characteristics}. These observations are consistent with numerical simulations demonstrating that CSs are naturally generated by plasma turbulence and contribute significantly to turbulent energy dissipation \citep{Carbone90,Servidio10:pop,Zhdankin13:apl,Wan16:phpl,Franci17,Cerri&califano17:njp,Azizabadi21:phpl}. The aim of the present study is to develop kinetic equilibrium models capable of describing the characteristic structure of CSs observed in solar wind turbulence. These models also provide a basis for investigating the dynamics and stability of similar CSs in other plasma environments.

Spacecraft observations show that CSs in the solar wind can be considered as locally one-dimensional and planar structures \citep{Knetter04:jgr,Artemyev19:jgr,Wang2024JGRA}. The turbulent origin suggests that the CSs should be predominantly tangential discontinuities
\citep{Shebalin83:jpp,Leamon00,Boldyrev06:prl,Mallet2017JPlPh}, consistent with
spacecraft observations showing that the magnetic field component across the CSs is almost always within the measurement uncertainty \citep{Wang2024JGRA}. Typically, the magnetic field rotates across the CS through a finite shear angle while maintaining an approximately constant magnitude\citep{Vasko2021ApJ,Lotekar2022ApJ,Vasko2024JGRA}. Accordingly, the local magnetic field structure can be represented as
\begin{equation}
\emph{\textbf{B}}=B_x(z)\,\hat{\emph{\textbf{x}}}+B_y(z)\,\hat{\emph{\textbf{y}}},
\label{eq:B_model}
\end{equation}
where $\emph{\textbf{B}}^2\approx {\rm const}$. We will assume that the magnetic field components are symmetric about the CS center, $B_x(-z)=-B_x(z)$ and $B_y(-z)=B_y(z)$, which is statistically the case according to observations\citep{Vasko2021ApJ,Lotekar2022ApJ,Vasko2024JGRA}. The reversing component $B_x$ and the guide field component $B_y$ approach uniform values at the CS boundaries, $\emph{\textbf{B}}|_{z=\pm \infty}=\pm B_0\,\hat{\emph{\textbf{x}}}+B_{\rm g}\,\hat{\emph{\textbf{y}}}$, so that the magnetic field rotates across the CS through shear angle 
\begin{equation}
\Delta \theta=2\tan^{-1} (B_0/B_{\rm g}).
\label{eq:shear}
\end{equation}
CSs with a strong guide field, $B_{\rm g}\gg B_0$, correspond to small magnetic shear angles, whereas those with a weak guide field, $B_{\rm g}\ll B_0$, correspond to shear angles approaching $180^\circ$. Spacecraft observations have shown that CSs span a broad range of magnetic shear angles and that magnetic field rotations across these structures typically occur over spatial scales comparable to ion kinetic scales \citep{Vasko2021ApJ,Lotekar2022ApJ,Vasko2024JGRA}. These structures are also observed under a broad range of background plasma conditions, with plasma beta values spanning $10^{-2}\lesssim\beta\lesssim10$ (Refs. \onlinecite{Shaikh26:pop} and \onlinecite{Shaikh2026ApJL}). Although the relative variation in magnetic field magnitude across the CSs increases with plasma beta, it remains below approximately $10\%$, even at $\beta\sim 10$ (Ref. \onlinecite{Shaikh26:pop}).



For one-dimensional equilibria with $\emph{\textbf{B}}^2\approx {\rm const}$, the current density is practically parallel to the local magnetic field, implying that CSs observed in the solar wind are nearly {\it force-free}. Although fluid models capable of describing the magnetic field structure of force-free CSs have been developed \citep{Zhang26:pop}, corresponding kinetic models are essentially lacking. One may suggest that the widely used Harris model\citep{Harris62} can be generalized to describe the characteristic structure of CSs in the solar wind. Indeed, a uniform guide field of arbitrary strength is readily included into the Harris model \citep{Galeev86:ssr}. The magnetic field in this generalized model is $\emph{\textbf{B}}=B_0\tanh(z/\lambda)\,\hat{\emph{\textbf{x}}}+B_{\rm g}\,\hat{\emph{\textbf{y}}}$, where $\lambda$ is the CS thickness, while the corresponding particle distribution functions are identical to those in the classical Harris model. Including a background plasma population also results in a non-vanishing plasma density at the CS boundaries \citep{Zelenyi&Krasnos79,Yoon06:phpl}, which is necessary to adequately reproduce the plasma density profiles observed across solar wind CSs \citep{Artemyev18:apj,Artemyev19:grl}. The generalized Harris models can describe some of the CSs observed in the solar wind, but they do not account for the characteristic increase in the guide field toward the CS central region \citep{Artemyev18:apj,Vasko2021ApJ,Lotekar2022ApJ,Vasko2024JGRA}. The models incorporating a nonuniform guide field have been developed to describe CSs at the Earth's magnetopause \citep{Alpers69,Lee&Kan79,Roth96:ssr,Kocharovsky16:phys_usp}, but these models are neither exactly nor approximately force-free.

There are purely force-free Harris models with the magnetic field $\emph{\textbf{B}}=B_0\,\tanh(z/\lambda)\,\hat{\emph{\textbf{x}}}+B_0\,{\rm sech}(z/\lambda)\,\hat{\emph{\textbf{y}}}$. One class of particle distribution functions consistent with this magnetic field structure was originally derived by Harrison and Neukirch \citep{Harrison09:prl}, while additional classes of distribution functions were identified in subsequent studies \citep{Allanson15:phpl,Allanson16:jpp,Kolotkov15:pop,Wilson18:jpp,Neukirch&Vasko20:apj,Boswell25:sop}. Kinetic models of partially force-free CSs with the magnetic field $\emph{\textbf{B}}=B_0\,\tanh(z/\lambda)\,\hat{\emph{\textbf{x}}}+\gamma B_0\,{\rm sech}(\gamma z/\lambda)\,\hat{\emph{\textbf{y}}}$, where $\gamma \in [0,1]$ is an arbitrary constant parameter, have also been developed\citep{Neukrich20:jpp}. Although all these models account for the increase in the guide field toward the CS central region, they have several important limitations. First, the guide field at the CS boundaries is exactly zero, so that the magnetic field rotates across the CS by precisely $180^\circ$. Second, the particle distribution functions obtained in these models always correspond to plasmas with $\beta>1$. Efforts to obtain explicit expressions for particle distribution functions for the case of $\beta<1$ have not been successful \citep{Allanson15:phpl,Allanson16:jpp,Wilson18:jpp}.  These limitations severely restrict the applicability of these models to solar wind CSs, which are observed over a broad range of shear angles and plasma beta values\citep{Shaikh26:pop,Shaikh2026ApJL}.

In this paper, we develop a class of models describing kinetic-scale, nearly force-free CSs that capture the characteristic features of CSs observed in the solar wind. The approach is inspired by that used to model kinetic-scale CSs in the Earth's magnetotail \citep{Sitnov00:jgr,Sitnov06:jgr,Zelenyi11:ppr,Zelenyi16:phys_usp,Egedal23:pop}, but is extended to account for the presence of a finite guide field. In Section \ref{sec:general}, we summarize the general approach to developing plasma equilibria. In Sections \ref{sec:why_not} and \ref{sec:specific_VDF}, the choice of particle distribution functions is discussed. In Section \ref{sec:normalized}, we introduce the normalized variables, critical models parameters, and discuss the method used to derive the equilibria. In Section \ref{sec:results}, we present the developed models, while in Section \ref{sec:discussion}, we discuss these models in the context of observations in the solar wind and other plasma environments.

\section{General approach \label{sec:general}}

We consider one-dimensional planar current sheets (CS) with two magnetic field components, $\emph{\textbf{B}}=B_x(z)\,\hat{\emph{\textbf{x}}}+B_y(z)\,\hat{\emph{\textbf{y}}}$, and one electric field component, $\emph{\textbf{E}}=E_z(z)\,\hat{\emph{\textbf{z}}}$. This electromagnetic field can be described by the vector potential $\emph{\textbf{A}}=A_{x}(z)\,\hat{\emph{\textbf{x}}}+A_y(z)\,\hat{\emph{\textbf{y}}}$ and the electrostatic potential $\varphi(z)$. Particle distribution functions consistent with this electromagnetic field must satisfy the stationary Vlasov equation. The conventional approach to satisfying this equation is to choose particle distribution functions in terms of the integrals of motion imposed by the symmetries of the electromagnetic field \citep{Schindler10:book}. This approach allows for the construction of a broad class of equilibrium models, although it does not exhaust all possible equilibria \citep{Grad61}.

In one-dimensional planar CSs, particle distribution functions can be chosen as $f_{\rm s}=f_{\rm s}(H_{\rm s},p_{x{\rm s}},p_{y{\rm s}})$, where $H_{\rm s}=m_{\rm s}\emph{\textbf{v}}^{2}/2+q_{\rm s}\varphi$ is the particle energy, $p_{x{\rm s}}=m_{\rm s}v_{x}+q_{\rm s}A_{x}$ and $p_{y{\rm s}}=m_{\rm s}v_{y}+q_{\rm s}A_{y}$ are two generalized momenta, $q_{\rm s}$ and $m_{\rm s}$ denote particle charge and mass, while $s=i,e$ corresponds to ion and electron species. The chosen particle distribution functions allow one to present Maxwell's equations in the following compact form\citep{Schindler10:book}: 
\begin{eqnarray}
    \frac{d^2\emph{\textbf{A}}}{dz^2}=-\mu_0\frac{\partial P_{zz}}{\partial \emph{\textbf{A}}},\;\;\;\;\;\;\; \frac{d^2\varphi}{dz^2}=-\frac{1}{\epsilon_0}\frac{\partial P_{zz}}{\partial \varphi}    
    \label{eq:A}
\end{eqnarray}
where $P_{zz}$ is one of the components of the plasma pressure tensor
\begin{eqnarray}
    P_{zz}(\emph{\textbf{A}},\varphi)=\sum_{{\rm s}=i,e}\int m_{\rm s}v_{z}^2\;f_{\rm s}(H_{\rm s},p_{x{\rm s}},p_{y{\rm s}})\,d^3\emph{\textbf{v}}.
    \label{eq:Pzz}
\end{eqnarray}
If the CS thickness substantially exceeds the Debye length, which is typically the case, the electrostatic potential can be directly related to the vector potential $\varphi=\varphi(\emph{\textbf{A}})$ through quasi-neutrality condition:
\begin{eqnarray}
    \frac{\partial P_{zz}}{\partial \varphi}=0.
    \label{eq:neutral}
\end{eqnarray}
In this case Eqs. (\ref{eq:A}) result in the pressure balance condition in the standard form:
\begin{eqnarray}
    \frac{\emph{\textbf{B}}^2}{2\mu_0}+P_{zz}={\rm const}
    \label{eq:balance}
\end{eqnarray}
Numerous one-dimensional equilibria have been developed to date  using either forward or inverse approaches. In the forward approach\citep{Roth96:ssr,Schindler12:phpl,Kocharovsky16:phys_usp}, one specifies particle distribution functions and resolves Eqs. (\ref{eq:A}) for the electromagnetic field, whereas in the inverse approach\citep{Channell76:pop,Allanson18:book,Neukirch18:ppcf}, one prescribes the electromagnetic field and resolves these equations to determine the corresponding distribution functions.



We follow the forward approach, but, in contrast to the conventional choice \(f_{\rm s}=f_{\rm s}(H_{\rm s},p_{x{\rm s}},p_{y{\rm s}})\), particle distribution functions are chosen in the form
\begin{eqnarray}
f_{\rm s}=f_{\rm s}(H_{\rm s},I_{z{\rm s}},p_{y{\rm s}}),
\label{eq:func_form}
\end{eqnarray}
where \(I_{z{\rm s}}=(2\pi)^{-1}\oint p_{z{\rm s}}\,dz\) is the quasi-adiabatic invariant originally introduced by B. Sonnerup \citep{Sonnerup71:jgr} and widely used for describing particle dynamics\citep{Buchner89,Egedal25:pop} and constructing plasma equilibria thereafter \citep{Sitnov00:jgr,Sitnov06:jgr,Zelenyi11:ppr,Zelenyi16:phys_usp,Egedal23:pop}. This quantity is computed by integrating over one period of particle oscillations across the CS:
\begin{eqnarray}
I_{z{\rm s}}=\frac{1}{2\pi}\oint \sqrt{2m_{\rm s}\left(H_{\rm s}-q_{\rm s}\,\varphi(z')\right)-\left(\emph{\textbf{P}}_{\rm s}-q_{\rm s}\,\emph{\textbf{A}}(z')\right)^2}\,dz',
\label{eq:Iz_def1}
\end{eqnarray}
where \(\emph{\textbf{P}}_{\rm s}\equiv(p_{x{\rm s}},p_{y{\rm s}})\). Importantly, in the considered electromagnetic field the quasi-adiabatic invariant is an {\it exact} integral of motion, because $I_{z{\rm s}}$ is merely a function of $H_{\rm s}$, $p_{x{\rm s}}$, and $p_{y{\rm s}}$. The functional form (\ref{eq:func_form}) belongs therefore to the general class of distribution functions that depend on \(H_{\rm s}\), \(p_{x{\rm s}}\), and \(p_{y{\rm s}}\), although the explicit dependence on these three integrals of motion cannot be determined until the electromagnetic field itself is known.

While Eqs. (\ref{eq:A})--(\ref{eq:neutral}) are elegant, hereafter we employ them in a more practical form:
\begin{gather}
    {\rm curl}\,\emph{\textbf{B}}=\mu_0\,\emph{\textbf{j}}, \label{eq:ampere1} \\ 
    \emph{\textbf{j}}=\sum_{{\rm s}=i,e}q_{\rm s}\int \emph{\textbf{v}}\,f_{\rm s}(H_{\rm s},I_{z{\rm s}},p_{y{\rm s}})\,d^{3}\emph{\textbf{v}}, \label{eq:j1}\\
   \sum_{{\rm s}=i,e}q_{\rm s}\int f_{\rm s}(H_{\rm s},I_{z{\rm s}},p_{y{\rm s}})\,d^{3}\emph{\textbf{v}}=0\label{eq:quasi_neutral}.
\end{gather}
In the present analysis, we simplify the presentation and reduce the number of free parameters in the model by assuming a Maxwellian electron distribution function, \(f_{\rm e}\propto \exp(-H_{\rm e}/T_{\rm e})\), with an electron temperature \(T_{\rm e}\) much smaller than the characteristic ion energy. This assumption allows us to neglect the effect of the electrostatic potential on the ion dynamics. Indeed, the electron density is given by \(n_{e}=n_{\infty}\exp(-q_{\rm e}\varphi/T_{\rm e})\), where \(n_{\infty}\) is the ion density at the CS boundaries, and the quasi-neutrality condition (\ref{eq:quasi_neutral}) yields \(\varphi=-(T_{\rm e}/q_{\rm e})\ln(q_{\rm i}n_{i}/|q_{\rm e}|n_{\infty})\), where $n_{i}=\int f_{\rm i}(H_{\rm i},I_{z{\rm i}},p_{y{\rm i}})\,d^3\boldsymbol{v}$ is the density of ions. Thus, the electrostatic potential is of the order of \(T_{\rm e}/q_{\rm e}\), and its effect on the ion dynamics can be neglected when the electron temperature is sufficiently low compared with the characteristic ion energy. Although models incorporating arbitrary electron distribution functions and electrostatic effects can be developed along the same lines, here we focus on ion-dominated CSs. The subscript \(s=i,e\) is omitted hereafter, as all particle quantities refer to the ion population.

The specific equations we solve in the present paper are
\begin{equation}
\begin{aligned}
    &{\rm curl}\,\emph{\textbf{B}}=\mu_0\,\emph{\textbf{j}}, \\
    &\emph{\textbf{j}}=q\int \emph{\textbf{v}}\,f(H,I_{z},p_{y})\,d^{3}\emph{\textbf{v}}.
\end{aligned}
\label{eq:ampere}
\end{equation}
The quasi-adiabatic invariant $I_{z}=I_{z}(z,\boldsymbol{v})$ is computed as follows:
\begin{eqnarray}
I_{z}=\frac{1}{2\pi}\oint \sqrt{m^2{\boldsymbol{v}^2-\left[m\boldsymbol{u}+q\emph{\textbf{A}}(z)-q\,\emph{\textbf{A}}(z')\right]^2}}\,dz',
\label{eq:Iz_def}
\end{eqnarray}
where $\boldsymbol{u}=v_{x}\,\hat{\boldsymbol{x}}+v_{y}\,\hat{\boldsymbol{y}}$. We demonstrate that Eq. (\ref{eq:ampere}) admits solutions corresponding to nearly force-free CSs ($\emph{\textbf{B}}^2\approx {\rm const}$) that satisfy the boundary conditions
\begin{eqnarray}
   \emph{\textbf{B}}|_{z=\pm\infty}=\pm B_0\,\hat{\emph{\textbf{x}}}+B_{\rm g}\,\hat{\emph{\textbf{y}}}.
   \label{eq:boundary}
\end{eqnarray}
and the following symmetry conditions:
\begin{eqnarray}
    B_{x}(-z)=-B_{x}(z),\;\;\;\;\;B_{y}(-z)=B_{y}(z).
\label{eq:symmetries}
\end{eqnarray}
The dependence of the quasi-adiabatic invariant (\ref{eq:Iz_def}) on the magnetic field is complicated, making analytical solution to Eq. (\ref{eq:ampere}) impractical. Instead, we employ an iterative procedure: starting from a reasonable initial approximation \(\emph{\textbf{B}}^{(1)}\), we compute the current density \(\emph{\textbf{j}}^{(1)}\) and then obtain the corresponding \(\emph{\textbf{B}}^{(2)}\) satisfying the boundary conditions (\ref{eq:boundary}). This procedure is repeated until convergence is achieved, although convergence is a subtle issue that we discuss below.

\section{Why not $f(H,I_{z})$?\label{sec:why_not}}

Importantly, a restricted class of distribution functions of the form \(f(H,I_{z})\), which do not explicitly depend on \(p_{y}\), is {\it not} suitable for developing the desired CS models. We consider specific particle distribution functions of this class in Section \ref{sec:results} and demonstrate that the iterative procedure used to solve Eq. (\ref{eq:ampere}) does not converge. Here, we provide a physical explanation for the absence of convergence that applies to the entire class of distribution functions that do not explicitly depend on \(p_{y}\).

Let us introduce the local inhomogeneity scale $L$ of the magnetic field: 
\begin{eqnarray}
    L^{-1}\equiv \frac{1}{B}\left|\frac{d\emph{\textbf{B}}}{dz}\right|
    \label{eq:non_uniform_scale}
\end{eqnarray}
If this scale substantially exceeds the characteristic particle gyroradius \(\rho\), the quasi-adiabatic invariant coincides, up to terms of order \(\rho/L\), with the first adiabatic invariant\citep{Sonnerup71:jgr,Buchner89}:
\begin{eqnarray}
    I_{z}=\frac{m\emph{\textbf{v}}_{\perp}^2}{2\omega}+\mathcal{O}(\rho/L)
    \label{eq:Iz_asymp}
\end{eqnarray}
where \(\omega=qB/m\) is the ion gyrofrequency. Similarly, the distribution functions of the form \(f(H,I_{z})\) can be presented as follows
\begin{eqnarray}
    f(H,I_{z})=f(H,\mu)+\mathcal{O}(\rho/L),
    \label{eq:f_asymp}
\end{eqnarray}
where \(\mu\equiv m\emph{\textbf{v}}_{\perp}^2/2\omega\) is the first adiabatic invariant. The explicit forms of the first-order terms in Eqs. (\ref{eq:Iz_asymp}) and (\ref{eq:f_asymp}) are provided in the Appendix. We also show there that, to leading order, the current density components parallel and perpendicular to the local magnetic field can be presented as follows:
\begin{equation}
\begin{aligned}
j_{||}&=\frac{P_{\parallel}-P_{\perp}}{B^{2}}\,({\rm curl}\,\emph{\textbf{B}})_{||}\\
j_{\perp}&=\frac{\partial }{\partial B}\left(\frac{P_{||}-P_{\perp}}{B}\right)\,({\rm curl}\,\emph{\textbf{B}})_{\perp}
\end{aligned}
\label{eq:J_asymptotic}
\end{equation}
where $({\rm curl}\,\emph{\textbf{B}})_{||}$ and $({\rm curl}\,\emph{\textbf{B}})_{\perp}$ are parallel and perpendicular components of ${\rm curl}\,\emph{\textbf{B}}$. Note that \(P_{\parallel}\) and \(P_{\perp}\) are the parallel and perpendicular components of the pressure tensor computed to leading order:
\begin{equation}
\begin{aligned}
    P_{\parallel}&=\int m v_{\parallel}^{2}\,f(H,\mu)\,d^{3}\emph{\textbf{v}},\\
    P_{\perp}&=\int \frac{m {\emph{\textbf{v}}}_{\perp}^2}{2}\,f(H,\mu)\,d^{3}\emph{\textbf{v}}.
\end{aligned}
\label{eq:Press}
\end{equation}
Both pressure tensor components are only functions of the magnetic field magnitude
\begin{eqnarray}
 P_{||}=P_{||}(B),\;\;\;\;\;\;\; P_{\perp}=P_{\perp}(B).
 \label{eq:Ppar_Pper}
\end{eqnarray}


The derived asymptotic expansions allow us to analyze the convergence of the iterative procedure for Eq. (\ref{eq:ampere}). If there exists a convergent solution, satisfying the boundary conditions (\ref{eq:boundary}), then at the CS boundaries the pressure anisotropy must satisfy the following condition:
\begin{eqnarray}
    \left(P_{||}-P_{\perp}\right)_{\infty}=\frac{B^{2}_{\infty}}{\mu_0}.
    \label{eq:firehose_inf}
\end{eqnarray}
where $B_{\infty}$ is the magnetic field magnitude at the CS boundary. Indeed, the magnetic field at the CS boundaries is asymptotically uniform, which implies \(\rho/L\rightarrow 0\). Taking into account the asymptotic expression (\ref{eq:J_asymptotic}) for the current density, the Maxwell's equation \({\rm curl}\,\emph{\textbf{B}}=\mu_0\,\emph{\textbf{j}}\) can be satisfied at the CS boundaries only if the condition (\ref{eq:firehose_inf}) holds. Practically, this condition is satisfied by the appropriate choice of the particle distribution functions at the CS boundaries.

We can now argue that the iterative procedure should have an asymptotic attractor associated with the magnetohydrodynamic limit. This attractor corresponds to CSs of ever-increasing spatial scale, with \(\rho/L\rightarrow 0\) and \(B(z)\rightarrow B_{\infty}\) across the {\it entire} CS. For this asymptotic attractor, the current density is described by Eq. (\ref{eq:J_asymptotic}) across the entire CS, so that Maxwell’s equation  \({\rm curl}\,\emph{\textbf{B}}=\mu_0\,\emph{\textbf{j}}\) is satisfied provided that $P_{||}-P_{\perp}={\emph{\textbf{B}}}^{2}/\mu_0$. This condition, however, is automatically satisfied across the entire CS because (a) it is satisfied at the CS boundaries by the appropriate choice of particle distribution functions (Eq. (\ref{eq:firehose_inf})) and (b) \(P_{||}\) and \(P_{\perp}\) depend only on the magnetic field magnitude (Eq. (\ref{eq:Ppar_Pper})). In accordance with this general argument, we have found in Section \ref{sec:results} that the iterative procedure does not converge for particle distributions of the form $f(H,I_{z})$.


For distributions of the form \(f(H,I_{z})\), the iterative procedure converges only for CS models with \(B_y=0\). Such models have previously been developed to describe CSs in the Earth's magnetotail \citep{Sitnov00:jgr,Zelenyi11:ppr,Zelenyi16:phys_usp,Egedal23:pop}. No asymptotic attractor emerges in this case because, at the CS center, where \(B_x=0\), the inhomogeneity scale \(L\), defined by Eq. (\ref{eq:non_uniform_scale}), formally vanishes. Consequently, \(\rho/L\) cannot be assumed to be small throughout the CS, precluding the existence of a magnetohydrodynamic limit. Although the convergence argument in this section was presented for Eq. (\ref{eq:ampere}), it also applies to the more general system of Eqs. (\ref{eq:ampere1})--(\ref{eq:quasi_neutral}) when the distribution functions of both particle species have the form $f_{\rm s}(H_{\rm s},I_{z{\rm s}})$.

\section{Distribution functions\label{sec:specific_VDF}}

The desired models of nearly force-free CSs can be developed only using distribution functions that explicitly depend on \(p_{y}\). There are likely numerous ion distribution functions of the form $f(H,I_{z},p_{y})$ that yield such models. We demonstrate models based on the simplest choice:
\begin{eqnarray}
    f=f_{\rm a}(H,I_{z})+f_{\rm h}(H,p_{y}).
    \label{eq:vdf_ad_har}
\end{eqnarray}
We choose $f_{\rm h}$ identical to that of the Harris model, $f_{\rm h}\propto \exp\left[-(H-u_{\rm h}p_{y})/T_{\rm h}\right]$, which can be written as follows\citep{Harris62}:
\begin{eqnarray}
    f_{\rm h}=n_{\rm h}^{\rm o}\left(\frac{m}{2\pi T_{\rm h}}\right)^{3/2}\,\exp\left[-\frac{m(\emph{\textbf{v}}-u_{\rm h}\,\hat{\emph{\textbf{y}}})^2}{2T_{\rm h}}+\frac{q{u_{\rm h}}}{T_{\rm h}}A_{y}\right].
\end{eqnarray} 
where $u_{\rm h}$ and $T_{\rm h}$ are the drift velocity and temperature of the Harris population, while $n_{{\rm h}}^{\rm o}$ is its density at the CS center, where, without loss of generality, we assume $A_{y}=0$. The distributions of the current and plasma density across the CS are given as follows:
\begin{eqnarray}
   n_{\rm h}=n_{\rm h}^{\rm o}\,\exp\left[\frac{qu_{\rm h}}{T_{\rm h}}A_{y}\right],\;\;\;\; j_{y{\rm h}}=q{n_{\rm h}^{\rm o}}{u_{\rm h}}\cdot \exp\left[\frac{qu_{\rm h}}{T_{\rm h}}A_{y}\right]. \label{eq:jyh}
\end{eqnarray}
Both quantities have identical profiles and vanish at the CS boundaries. Therefore, the total ion density and ion temperatures at the CS boundaries coincide with those of the population described by the distribution function \(f_{\rm a}(H,I_z)\), hereafter referred to as the quasi-adiabatic population.

The distribution function \(f_{\rm a}(H,I_z)\) is chosen such that, at the CS boundaries, we have
\begin{eqnarray}
f_{\rm a}|_{z=\pm \infty}=\mathcal{N}\,\exp\left[-\frac{\left(|v_{\parallel}|-v_{\rm D}\right)^2+\emph{\textbf{v}}_{\perp}^2}{v_{\rm T}^{2}}\right],
\label{eq:f_boundary}
\end{eqnarray}
where \(v_{||}\) and \(\emph{\textbf{v}}_{\perp}\) are velocity components parallel and perpendicular to the magnetic field, while   $\mathcal{N}=n_{\rm \infty}\,v_{\rm T}^{-3}\pi^{-3/2}\,\left[1+{\rm erf}(v_{\rm D}/v_{\rm T})\right]^{-1}$ is a normalization constant. This distribution function corresponds to two ion populations, each with density \(n_{\rm \infty}/2\) and thermal speed \(v_{\rm T}\), streaming parallel and antiparallel to the magnetic field with the drift speed \(v_{\rm D}\). The perpendicular temperature of the quasi-adiabatic population at the CS boundaries is $T_{\perp\infty}\equiv mv_{\rm T}^2/2$, while its parallel temperature is larger:
\begin{eqnarray}
T_{||\infty}=T_{\perp\infty}\left[1+2\frac{v_{\rm D}^2}{v_{\rm T}^2}+\frac{2}{\pi^{1/2}}\frac{(v_{\rm D}/v_{\rm T})\;e^{-v_{\rm D}^2/v_{\rm T}^2}}{1+{\rm erf}(v_{\rm D}/v_{\rm T})}\right].
\label{eq:Tpar}
\end{eqnarray}
The distribution function \(f_{\rm a}(H,I_z)\) that reduces to the chosen form at the boundaries is given by
\begin{eqnarray}
f_{\rm a}(H,I_{z}) =
\left[
\begin{array}{ll}
f_{>}(H,I_z), & m\emph{\textbf{v}}^2 \geq 2\omega_\infty I_z,\\
f_{<}(H,I_z), & m\emph{\textbf{v}}^2 < 2\omega_\infty I_z.
\end{array}
\right.
\label{eq:vdf_a}
\end{eqnarray}
where \(\omega_{\infty}=qB_{\infty}/m\) is the gyrofrequency at the CS boundaries, while the distribution functions $f_{>}$ and $f_{<}$ are given as follows:
\begin{equation}
\begin{aligned}
f_{>} &= \mathcal{N}\,
\exp\left[
-\frac{
\left(\left[v^{2}-2\omega_{\infty}I_{z}/m\right]^{1/2}-v_{\rm D}\right)^{2}
+2\omega_{\infty}I_{z}/m
}{v_{\rm T}^2}
\right],\\
f_{<} &= \mathcal{N}\,
\exp\left[
-\frac{\emph{\textbf{v}}^{2}+v_{\rm D}^2}{v_{\rm T}^2}
\right].
\end{aligned}
\label{eq:vdf}
\end{equation}

Eq. (\ref{eq:vdf}) indeed coincides with the prescribed boundary distribution (\ref{eq:f_boundary}) because, in a uniform magnetic field, the quasi-adiabatic invariant reduces to the first adiabatic invariant, \(I_z=m\emph{\textbf{v}}_{\perp}^2/2\,\omega_{\infty}\). While at the boundaries we always have \(m\emph{\textbf{v}}^2\geq 2\omega_\infty I_z\), at any point within the CS there are regions of phase space where \(m\emph{\textbf{v}}^2<2\omega_\infty I_z\). In these latter regions, the distribution function \(f_{<}(H,I_z)\) is chosen such that \(f_{\rm a}(H,I_{z})\) remains continuous throughout the entire phase space. The chosen functional form of $f_{\rm a}(H_{z},I_{z})$ is identical to that used in models of CSs in the Earth's magnetotail with zero guide field \citep{Sitnov00:jgr,Zelenyi11:ppr,Zelenyi16:phys_usp}. However, in our models, the total distribution function (\ref{eq:vdf_ad_har}) also incorporates a Harris population and therefore explicitly depends on $p_{y}$, which is essential for developing models with a finite guide field.


\section{Normalized variables\label{sec:normalized}}


It is convenient to introduce the following normalized variables: $z\rightarrow z/\rho_{\rm 0}$, $\emph{\textbf{v}}\rightarrow \emph{\textbf{v}}/v_{\rm T}$, and  $\emph{\textbf{B}}\rightarrow \emph{\textbf{B}}/B_0$, where $\rho_{\rm 0}=v_{{\rm T}}/\omega_{0}$ is the thermal ion gyroradius in the magnetic field $B_0$, while $\omega_0=qB_0/m$ is the corresponding gyrofrequency. The plasma densities of the Harris and quasi-adiabatic populations are normalized by the total plasma density value $n_{\rm \infty}$ at the CS boundary, while the current densities are normalized by $qn_{\rm \infty}v_{\rm T}$. Hereafter, for all the normalized quantities we keep the original notations. In these normalized variables Eq. (\ref{eq:ampere}) can be written as follows
\begin{eqnarray}
\frac{dB_{x}}{dz}=\beta_0\,(j_{y{\rm a}}+\,j_{y{\rm h }}),\,\,\,\,\,\frac{dB_{y}}{dz}=-\beta_0\,j_{x{\rm a}},
\label{eq:norm_ampere}
\end{eqnarray}
where $\beta_0=2\mu_0n_{\rm \infty}T_{\perp\infty}/B_0^2$. The Harris population contributes only to the $y$-component of the current density
\begin{eqnarray}
    j_{y{\rm h}}=\frac{n_{\rm h}^{\rm o}}{n_{\rm \infty}}\frac{u_{\rm h}}{v_{\rm T}}\exp\left[-\frac{u_{\rm h}v_{\rm T}}{T_{\rm h}}\int_0^{z} B_{x}(z')\,dz'\right],
    \label{eq:norm_jh}
\end{eqnarray}
while the quasi-adiabatic population contributes to both current density components: 
\begin{eqnarray}
    \emph{\textbf{j}}_{\rm a}=\int \emph{\textbf{v}}\,f_{\rm a}(\emph{\textbf{v}}^2,I_{z})\,d^{3}\emph{\textbf{v}}.
    \label{eq:norm_ja}
\end{eqnarray}
The normalized expression for the distribution function $f_{\rm a}$ can be obtained directly from Eq. (\ref{eq:vdf}), while the quasi-adiabatic invariant normalized as $I_{z}\rightarrow I_{z}/mv_{\rm T}\rho_0$ is given as follows:
\begin{eqnarray}
    I_{z}=\frac{1}{2\pi}\oint \sqrt{\emph{\textbf{v}}^2-\left[\emph{\textbf{v}}+\emph{\textbf{A}}(z)-\emph{\textbf{A}}(z')\right]^{2}}\,dz'
    \label{eq:norm_Iz}
\end{eqnarray}
where $\emph{\textbf{A}}(z)=\hat{\emph{\textbf{x}}}\,\int_0^{z}B_{y}(z')\,dz'-\hat{\emph{\textbf{y}}}\,\int_0^{z} B_{x}(z')\,dz'$.


The iterative procedure used to solve Eq.~(\ref{eq:norm_ampere}) is implemented as follows. Starting from an initial magnetic field $\emph{\textbf{B}}^{(1)}$, we compute the quasi-adiabatic invariant using Eq.~(\ref{eq:norm_Iz}) and determine the total particle current density $\emph{\textbf{j}}^{(1)}$ using Eqs.~(\ref{eq:norm_jh}) and (\ref{eq:norm_ja}). This current density is used to compute the magnetic field $\emph{\textbf{B}}^{(2)}$ from Eq.~(\ref{eq:norm_ampere}), subject to the boundary conditions $B_{x}(0)=0$ and $B_{y}(+\infty)=B_{\rm g}/B_0$. To ensure that the magnetic field satisfies the boundary condition $B_{x}(\pm\infty)=\pm 1$, the parameter $\beta_0$ is adjusted at each interaction according to \(\beta_0^{-1}=\int_0^{\infty} j_{y}\,dz\). 
This last condition effectively determines the plasma beta at the CS boundary:
\begin{eqnarray}
    \beta_{\infty}=\frac{2\mu_0\,n_{\rm \infty}\,T_{\perp\infty}}{B_{\infty}^2},
    \label{eq:beta_inf}
\end{eqnarray}
which is related to $\beta_0$ as $\beta_{\infty}=\beta_0\,B_0^2/B_{\infty}^2$.

In the present paper, we reduce the number of free parameters of the model by assuming fixed values of the temperature and drift velocity of the Harris population: $T_{\rm h}=T_{\perp\infty}$ and $u_{\rm h}=v_{\rm T}$. This leaves three model parameters: $n_{\rm h}^{\rm o}/n_{\infty}$, $v_{\rm D}/v_{\rm T}$, and $B_{\rm g}/B_0$. Alternatively, we can use
\begin{eqnarray}
n_{\rm h}^{\rm o}/n_{\infty},\;\;\;
v_{\rm D}/v_{\rm T},\;\;\;
{\rm and}\;\;\;
\Delta\theta,
\end{eqnarray}
where $\Delta\theta$ is the shear angle through which the magnetic field rotates across the CS:
\begin{eqnarray}
\Delta\theta=2\tan^{-1}(B_0/B_{\rm g}).
\label{eq:shear}
\end{eqnarray}
If the iterative procedure converges, it settles on a specific $\beta_{\infty}$, implying that the plasma beta at the CS boundaries is determined by the model parameters:
\begin{eqnarray}
\beta_{\infty}
=\beta_{\infty}(n_{\rm h}^{\rm o}/n_{\rm \infty},v_{\rm D}/v_{\rm T},\Delta \theta).
\end{eqnarray}



\section{Developed models\label{sec:results}}


\subsection{Absence of convergence for $f(H,I_{z})$}

We first demonstrate that the iterative procedure for Eq. (\ref{eq:norm_ampere}) does not converge in the case of $n_{\rm h}^{\rm o}/n_{\infty}=0$, which corresponds to the distribution function (\ref{eq:vdf_ad_har}) dependent only on $H$ and $I_{z}$, i.e. $f=f_{\rm a}(H,I_{z})$. The lack of convergence is observed for all combinations of the remaining parameters, $v_{\rm D}/v_{\rm T}$ and $\Delta\theta$, that we have tested, regardless of the magnetic field $\emph{\textbf{B}}^{(1)}$ used to initiate the iterative procedure. In this section we present results for $v_{\rm D}/v_{\rm T}=1$ and $\Delta\theta=90^{\circ}$, corresponding to $B_{\rm g}/B_0=1$, with the iterative procedure initiated by $\emph{\textbf{B}}^{(1)}=\hat{\emph{\textbf{x}}}\,\tanh{z}+\hat{\emph{\textbf{y}}}\,B_{\rm g }/B_0$.

\begin{figure*}[t]
\centering
\includegraphics[width=\textwidth]{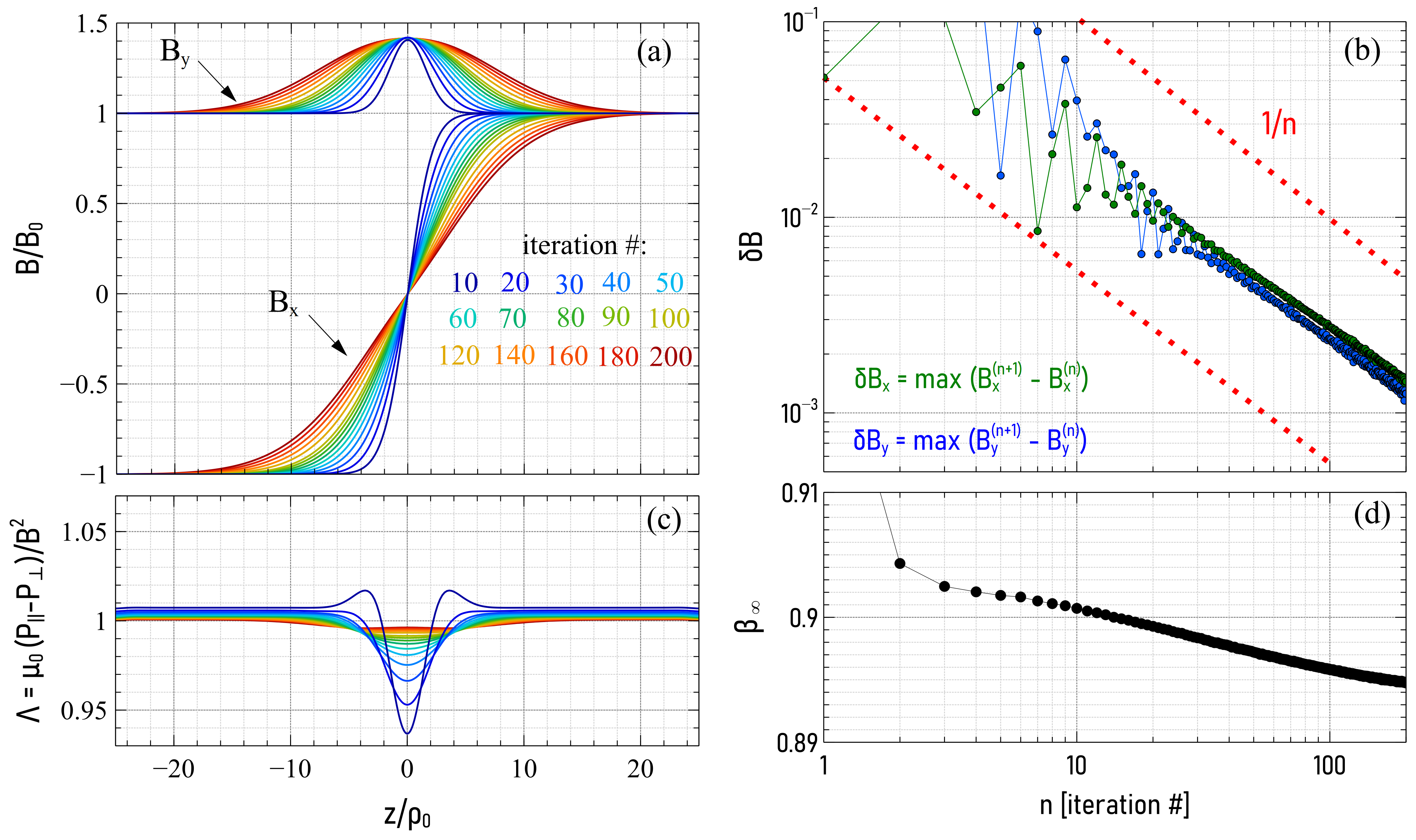}
\caption{Demonstration of the absence of convergence for distribution functions of the form $f(H,I_{z})$: (a) magnetic field profiles $B_{x}$ and $B_{y}$ obtained during the first 200 iterations of the iterative procedure; (b) residuals $\delta B_{x}^{(n)}$ and $\delta B_{y}^{(n)}$ between two successive approximations; (c) profiles of $\Lambda=\mu_0(P_{\parallel}-P_{\perp})/B^{2}$; and (d) plasma beta $\beta_{\infty}$ at the CS boundary.}
\label{fig1}
\end{figure*}

Figure \ref{fig1} presents the results of 200 iterations of the iterative procedure. Panel (a) demonstrates that we merely obtain CSs with progressively increasing spatial scales, clearly indicating the absence of convergence. Panel (b) shows that convergence is not achieved despite the fact that the residuals $\delta B_{x}^{(n)}={\rm max}\, (B_{x}^{(n+1)}-B_{x}^{(n)})$ and
$\delta B_{y}^{(n)}={\rm max}\,(B_{y}^{(n+1)}-B_{y}^{(n)})$
between magnetic fields obtained in two successive iterations
decrease with increasing iteration number. Panel (c) indicates that in accordance with our discussion in Section \ref{sec:why_not} the parameter $\Lambda=\mu_0(P_{||}-P_{\perp})/B^{2}$  gradually approaches 1 across the entire CS. The magnetic field magnitude also becomes increasingly uniform (not shown). Panel (d) demonstrates that the plasma beta at the CS boundaries approaches an asymptotic value of $\beta_{\infty}\approx 0.895$, which could be anticipated from Eq. (\ref{eq:firehose_inf}). Taking into account the relation (\ref{eq:Tpar}) between the parallel and perpendicular temperatures at the CS boundaries, Eq. (\ref{eq:firehose_inf}) reduces to
\begin{eqnarray}
    \beta_{\infty}^{-1}=\frac{v_{\rm D}^2}{v_{\rm T}^2}+\frac{v_{\rm D}/v_{\rm T}}{\pi^{1/2}}\frac{e^{-v_{\rm D}^2/v_{\rm T}^2}}{1+{\rm erf}(v_{\rm D}/v_{\rm T})}.
    \label{eq:asymptotic_beta}
\end{eqnarray}
For $v_{\rm D}/v_{\rm T}=1$, this relation yields an asymptotic value of $\beta_{\infty}\approx 0.898$, which is consistent with the numerical result within the accuracy of the numerical scheme.




The physical explanation for the absence of convergence is provided in Section \ref{sec:why_not}. The presented example shows that requiring the residuals $\delta B_{x}^{(n)}$ and $\delta B_{y}^{(n)}$ to be sufficiently small is not a sufficient condition for convergence. Indeed, if a solution exists and we seek to obtain it using an iterative procedure, it can be represented as $\emph{\textbf{B}}=\emph{\textbf{B}}^{(1)}+\sum_{n=1}^{\infty}(\,\emph{\textbf{B}}^{(n+1)}-\emph{\textbf{B}}^{(n)}\,)$. In practice, the solution is approximated after a finite number \(N\) of iterations, while the error associated with terminating the iterative procedure is determined by the remainder
\begin{eqnarray}
    \emph{\textbf{B}}-\emph{\textbf{B}}^{(N)}
=\sum_{n=N}^{\infty}
(\emph{\textbf{B}}^{(n+1)}-\emph{\textbf{B}}^{(n)}).
\label{eq:remainder}
\end{eqnarray}
To guarantee convergence one must ensure that the infinite series representing the remainder converge, which requires that the residuals decrease sufficiently rapidly with $n$. In the case presented in Figure \ref{fig1}, we observe that the residuals remain positive and decrease more slowly than $1/n$, indicating that the corresponding infinite series diverge.

\subsection{CS models for various $n_{\rm h}^{\rm o}/n_{\rm \infty}$}

In this section, we demonstrate that the iterative procedure for Eq. (\ref{eq:norm_ampere}) converges for distribution functions (\ref{eq:vdf_ad_har}) explicitly dependent on $p_{y}$, which is reached by including Harris population. We present the results for various values $n_{\rm h}^{\rm o}/n_{\rm \infty}$ of the density of the Harris population, while keeping $v_{\rm D}/v_{\rm T}=1$ and $\Delta\theta=90^{\circ}$ fixed. The same converged solutions have been obtained for all the tested initial magnetic fields $\emph{\textbf{B}}^{(1)}$, while here we present the results for $\emph{\textbf{B}}^{(1)}=\hat{\emph{\textbf{x}}}\,\tanh{z}+\hat{\emph{\textbf{y}}}\,B_{\rm g}/B_0$. We begin by demonstrating convergence for the case of $n_{\rm h}^{\rm o}/n_{\infty}=0.025$ and then vary this parameter to examine its effect on the equilibrium CS structure.

\begin{figure*}[t]
\centering
\includegraphics[width=\textwidth]{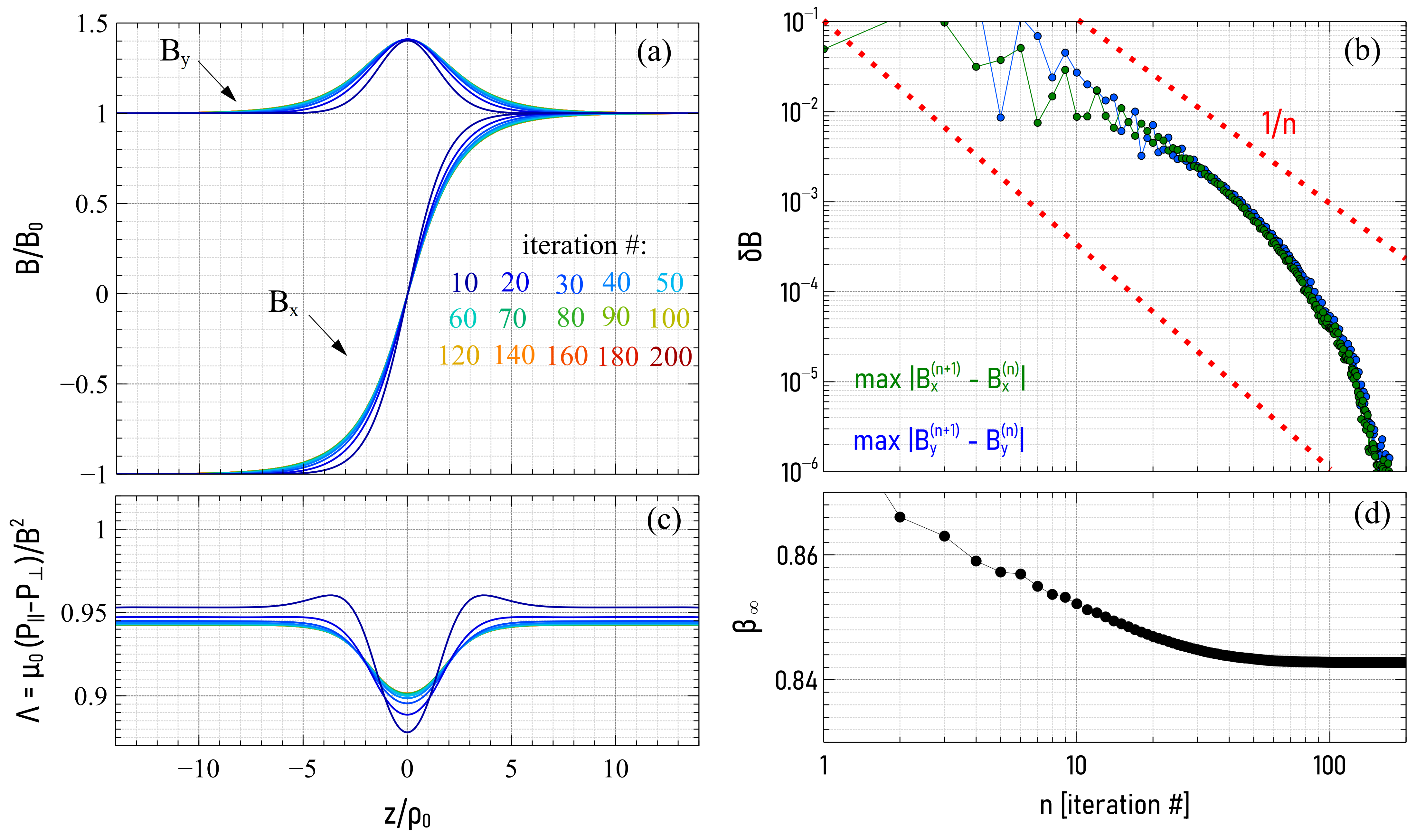}
\caption{Results of the iterative procedure for the distribution function (\ref{eq:vdf_ad_har}) with the density of the Harris population of $n_{h}^{\rm o}/n_{\infty}=0.025$. The other parameters of the models are $v_{\rm D}/v_{\rm T}=1$ and $\Delta \theta=90^{\circ}$. The format of the figure is identical to that of Figure \ref{fig1}: (a) magnetic field profiles $B_{x}$ and $B_{y}$ obtained during the first 200 iterations of the iterative procedure; (b) absolute values of the residuals $\delta B_{x}^{(n)}$ and $\delta B_{y}^{(n)}$; (c) profiles of $\Lambda=\mu_0(P_{\parallel}-P_{\perp})/B^{2}$; and (d) plasma beta $\beta_{\infty}$ at the CS boundary.}
\label{fig2}
\end{figure*}

Figure \ref{fig2} presents the results of 200 iterations of the iterative procedure for the case of $n_{\rm h}^{\rm o}/n_{\infty}=0.025$. Panel (a) shows the magnetic field components obtained at different iterations, while panel (b) presents the corresponding residuals $\delta B_{x}^{(n)}$ and $\delta B_{y}^{(n)}$. For $n\gtrsim 40$ both residuals decrease substantially faster than $1/n$, reaching values of the order of $10^{-6}$ at $n=200$. This rapid decrease indicates that the remainder in Eq. (\ref{eq:remainder}) and, hence, the iterative procedure should converge. We will consider the magnetic field obtained at $n=200$ to be the converged solution, as it represents the actual converged solution with an accuracy of $10^{-6}$. Panel (c) shows that, in the converged solution, $\Lambda(z)=\mu_0(P_{\parallel}-P_{\perp})/B^{2}$ is nearly constant across the entire CS, while its value at the CS boundaries is $\Lambda_{\infty}\approx 0.94$. Panel (d) shows that the plasma beta at the CS boundaries in the converged solution is $\beta_{\infty}\approx 0.84$.

Figure \ref{fig25} presents the plasma parameters of the quasi-adiabatic and Harris populations for this model. Panel (a) shows that the density of the quasi-adiabatic population equals $n_{\infty}$ at the CS boundaries and decreases by only about 1\% toward the center of the CS. In contrast, the density of the Harris population reaches $0.025\,n_{\infty}$ at the CS center and vanishes at the CS boundaries. The total ion density increases toward the CS central region by about 1\%, thus remaining practically uniform across the CS. Panel (b) presents the magnetic field pressure $B^2/2\mu_0$ and the pressure tensor component $P_{zz}$ relevant to the pressure balance condition (\ref{eq:balance}). All pressure terms are normalized to $B_{\infty}^{2}/2\mu_0$, the magnetic field pressure at the CS boundaries. Both the magnetic field pressure and the pressure of the quasi-adiabatic population decrease toward the CS central region by about 1\%. In contrast, the pressure of the Harris population increases, ensuring that the total pressure $P_{zz}+B^2/2\mu_0$ remains uniform across the entire CS to an accuracy of order $0.01\%$ (not shown). Thus, the developed CS model satisfies the pressure balance condition (\ref{eq:balance}). Panel (c) shows that the quasi-adiabatic population provides the dominant contribution to the current density $j_{y}$, whereas the relative contribution of the Harris population to that component is less than 10\%. The current density component $j_{x}$ is entirely due to the quasi-adiabatic population.

The kinetic nature of this CS model is illustrated in panels (d)--(f), which present the velocity distribution function of the quasi-adiabatic population. We show the reduced distribution function $f_{\rm a}^{\rm 2D}(v_x,v_y,z)=\int f_{\rm a}(\emph{\textbf{v}},z)\,dv_z$, obtained by integrating over the velocity component $v_z$. The reduced distribution function is shown at $z/\rho_0=10$, $0$, and $2$, corresponding to the CS boundary, the CS center, and an intermediate position where the current density component $j_x$ reaches its maximum, respectively. The distribution function clearly exhibits two counter-streaming ion populations whose bulk velocities in the $(v_x,v_y)$ plane are closely aligned with the local magnetic field. The two counter-streaming populations are identical at the CS boundaries but become asymmetric within the CS, resulting in a net current density directed predominantly along the local magnetic field. 

Figure \ref{fig3} presents the converged solutions obtained for various density values of the Harris population, including $n_{\rm h}^{\rm o}/n_{\infty}=0.025$, $0.05$, $0.1$, $0.2$, and $0.3$. Panels (a) and (b) present the magnetic field profiles across the CSs, demonstrating that higher values of $n_{h}^{\rm o}/n_{\infty}$ result in smaller CS thicknesses and a stronger magnetic field depression near the CS center. These trends are physically reasonable, as increasing the density of the Harris population enhances both the current density and the plasma pressure near the CS center. Over the considered parameter range, the CSs remain approximately force-free ($B^{2}\approx {\rm const}$), as the magnetic field depression near the CS center varies from about 0.03\% at $n_{\rm h}^{\rm o}/n_{\infty}=0.025$ to only about 6.7\% at $n_{\rm h}^{\rm o}/n_{\infty}=0.3$. Panel (c) shows that higher values of $n_{h}^{\rm o}/n_{\infty}$ result in smaller values of the parameter $\Lambda(z)=\mu_0 (P_{||}-P_{\perp})/B^{2}$ at the CS boundaries. This trend is expected, given that in the classical Harris model this parameter vanishes at the boundaries. The plasma beta $\beta_{\infty}$ at the CS boundaries is uniquely related to $\Lambda_{\infty}$ through the following relation:
\begin{eqnarray}
    \Lambda_{\infty}\,\beta_{\infty}^{-1}=
    \frac{v_{\rm D}^2}{v_{\rm T}^2}
    +\frac{v_{\rm D}/v_{\rm T}}{\pi^{1/2}}
    \frac{e^{-v_{\rm D}^2/v_{\rm T}^2}}
    {1+{\rm erf}(v_{\rm D}/v_{\rm T})}.
    \label{eq:asymptotic_beta_new}
\end{eqnarray}
For distribution functions dependent only on $H$ and $I_z$, we must have $\Lambda_{\infty}=1$, and Eq.~(\ref{eq:asymptotic_beta_new}) reduces to Eq.~(\ref{eq:asymptotic_beta}). In contrast, for distribution functions that explicitly depend on $p_y$, $\Lambda_{\infty}$ is determined through the iterative procedure. As $n_{h}^{\rm o}/n_{\infty}$ increases from 0.025 to 0.3, we find that $\Lambda_{\infty}$ decreases from about 0.94 to 0.64, implying that $\beta_{\infty}$ decreases from about 0.84 to approximately 0.57. Thus, all the CS models presented have $\beta_{\infty}<1$ at the CS boundaries, with the plasma beta remaining nearly uniform across the entire CS.

\subsection{CS models for various $\Delta \theta$ and $v_{\rm D}/v_{\rm T}$}

In this section, we keep the density of the Harris population fixed at $n_{\rm h}^{\rm o}/n_{\infty}=0.1$ and present converged solutions for various values of the drift parameter $v_{\rm D}/v_{\rm T}$ and the guide field $B_{\rm g}/B_0$ at the CS boundaries. Note that, through Eq. (\ref{eq:shear}), the guide field value $B_{\rm g}/B_0$ uniquely determines the shear angle $\Delta\theta$ through which the magnetic field rotates across the CS. We begin by presenting the models developed for three values of the drift parameter, $v_{\rm D}/v_{\rm T}=1, 2$, and 3, and three values of the guide field, $B_{\rm g}/B_0=0.1, 1$, and 4, corresponding to shear angles $\Delta\theta\approx 28^{\circ}, 90^{\circ}$, and $168^{\circ}$, respectively.

Figure \ref{fig4} presents the magnetic field components $B_{x}$ and $B_{y}$, as well as the magnetic field magnitude, for the CS models developed for different combinations of $v_{\rm D}/v_{\rm T}$ and $\Delta \theta$. In all cases, the magnetic field magnitude is nearly uniform across the CS, $B\approx B_{\infty}$. The variation $\Delta B_{\rm max}\equiv B_{\infty}-B(0)$ in the magnetic field magnitude between the CS boundaries and the CS center does not exceed $0.03\,B_{\infty}$. The panels also demonstrate that both the drift parameter $v_{\rm D}/v_{\rm T}$ and the guide field strength $B_{\rm g}/B_0$ at the CS boundaries affect the CS thickness. Larger values of either parameter result in thinner CSs when the thickness is expressed in units of $\rho_0$.


We have developed models for a broader range of combinations of $v_{\rm D}/v_{\rm T}$ and $\Delta\theta$. For each CS model, we determine the converged plasma beta $\beta_{\infty}$ at the CS boundaries and the relative depression of the magnetic field magnitude $\Delta B_{\rm max}/B_{\infty}$. We also define the CS thickness $\lambda_{\rm CS}$ in units of $\rho_0$ through the condition $B_{x}(z_{*})/B_0=0.76$ at $z_{*}=\lambda_{\rm CS}/\rho_0$. This condition approximately reproduces the standard definition of the CS thickness for the Harris model, whose magnetic field profile is $B_{x}(z)=B_0\tanh(z/\lambda_{\rm CS})$. This allows us to determine the normalized CS thickness $\lambda_{\rm CS}/\rho_0$ as a function of $\Delta\theta$ and $v_{\rm D}/v_{\rm T}$. Although we have normalized spatial scales to $\rho_0=v_{\rm T}/\omega_0$ (Section \ref{sec:normalized}), more physically relevant scales are the ion thermal gyroradius at the CS boundaries, $\rho_{\infty}=v_{\rm T}/\omega_{\infty}=\rho_0 B_0/B_{\infty}$, and the ion inertial length $\lambda_{\infty}$, which is related to $\rho_{\infty}$ through the standard relation $\lambda_{\infty}=\rho_{\infty}\,\beta_{\infty}^{-1/2}$. Accordingly, for each CS model, we determine the normalized thicknesses $\lambda_{\rm CS}/\rho_{\infty}$ and $\lambda_{\rm CS}/\lambda_{\infty}$.

Figure \ref{fig5} summarizes the dependence of various characteristics of the CS models on the shear angle $\Delta\theta$ and the drift parameter $v_{\rm D}/v_{\rm T}$. Panel (a) shows that, in the developed models, $\beta_{\infty}$ varies from about 0.1 to 1 and depends primarily on $v_{\rm D}/v_{\rm T}$. The observed trend that lower values of plasma beta correspond to larger values of $v_{\rm D}/v_{\rm T}$ could be anticipated from Eq. (\ref{eq:asymptotic_beta_new}). Panel (b) presents the relative depression of the magnetic field magnitude $\Delta B_{\rm max}/B_{\infty}$ demonstrating that all converged solutions have nearly uniform magnetic field magnitudes, with $\Delta B_{\rm max}/B_{\infty}$ ranging from about 0.003 to 0.03. Comparison of panels (a) and (b) also shows that CSs with larger plasma beta $\beta_{\infty}$ exhibit larger depressions of the magnetic field magnitude. Panels (c) and (d) show that the developed CSs represent genuinely kinetic-scale equilibria, with thicknesses of the order of a few ion inertial lengths or ion thermal gyroradii. Comparison of panels (a) and (d) reveals a trend in which the CS thickness, expressed in units of the ion inertial length, $\lambda_{\rm CS}/\lambda_{\infty}$, tends to increase with $\beta_{\infty}$. Taken together, these results demonstrate that the developed models describe kinetic-scale, nearly force-free CSs over a broad range of shear angles and plasma beta values.

\section{Discussion and conclusions \label{sec:discussion}}

The primary motivation for developing the presented models is the observation of nearly force-free CSs in the solar wind over a broad range of heliocentric distances \citep{Lotekar2022ApJ,Zhang26:apj,Albert26:arxiv,Vasquez2007JGRA,Podesta2017JGRA,Vasko2021ApJ,Vasko2022ApJ,Artemyev18:apj,Vasko2024JGRA,Zhang25:jgr}. We have focused on models of tangential discontinuities with the magnetic field described by Eq. (\ref{eq:B_model}) because, for CSs observed in the solar wind, the magnetic field component normal to the CS is small and almost always within the measurement uncertainty \citep{Wang2024JGRA}. Unlike most previous kinetic models of one-dimensional tangential discontinuities \citep{Alpers69,Lee&Kan79,Roth96:ssr,Kocharovsky16:phys_usp,Neukirch18:ppcf}, which employ particle distribution functions of the form $f(H,p_{x},p_{y})$, our approach is based on distribution functions that depend on $H$, $p_{y}$, and the quasi-adiabatic invariant $I_{z}$. We emphasize that the use of $I_z$ represents a different way of specifying the particle distribution function rather than an expansion of the set of possible distribution functions. This is because, for one-dimensional tangential discontinuities, $I_z$ is simply a function of $H$, $p_x$, and $p_y$, even though its explicit dependence cannot be determined until the self-consistent electromagnetic field is known.


The use of the quasi-adiabatic invariant is inspired by kinetic models of CSs in the Earth's magnetotail \citep{Sitnov00:jgr,Zelenyi11:ppr,Zelenyi16:phys_usp,Egedal23:pop}, where distribution functions of the form $f(H,I_{z})$ have been employed for one-dimensional CSs with zero guide field. We have demonstrated that the inclusion of $p_{y}$ in the distribution function is essential for obtaining converged solutions in the presence of a finite guide field. There are most likely numerous distribution functions of the form $f(H,I_{z},p_{y})$ that can give rise to nearly force-free CSs. In this paper, however, we have presented models for a particular class of ion distribution functions, $f=f_{\rm a}(H,I_{z})+f_{\rm h}(H,p_{y})$, corresponding to a linear combination of quasi-adiabatic and Harris ion populations. We have reduced the number of free model parameters by fixing all parameters of the Harris population except its relative density. We have also assumed cold Maxwellian electrons, which has allowed us to neglect the current carried by this population and electrostatic effects. In principle, the effects of electrons can be included following an approach similar to that used for ions\citep{Sitnov06:jgr}, which we leave for future studies.



\begin{figure*}[t]
\centering
\includegraphics[width=\textwidth]{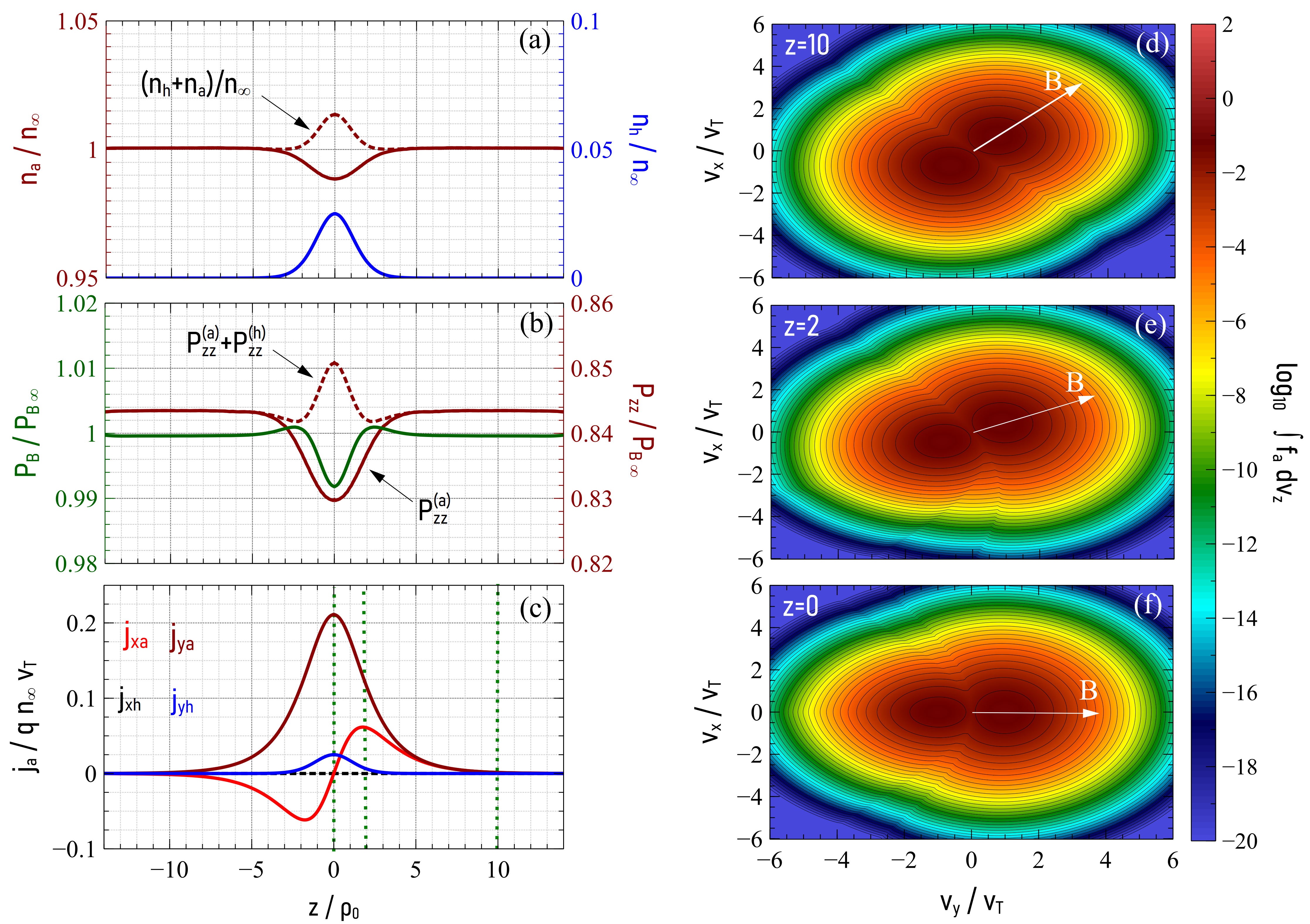}
\caption{Variation of plasma parameters for the model with $n_{\rm h}^{\rm o}/n_{\infty}=0.025$, $v_{\rm D}/v_{\rm T}=1$, and $\Delta \theta=90^{\circ}$: (a) density profiles of the quasi-adiabatic and Harris ion populations, normalized by the total ion density at the CS boundaries $n_{\infty}$; (b) magnetic pressure, $P_{\rm B}=B^2/2\mu_0$, total ion pressure $P_{zz}$, and the pressure $P_{zz}$ of the quasi-adiabatic ion population; all pressure terms are normalized to the magnetic field pressure at the CS boundaries, $P_{\rm B\infty}=B_{\infty}^2/2\mu_0$; (c) current density components of the quasi-adiabatic and Harris ion populations, normalized by $qn_{\infty}v_{\rm T}$; (d)--(f) reduced distribution functions of the quasi-adiabatic ion population, $f_{\rm a}^{(\rm 2D)}(v_{x},v_{y})=\int dv_{z}\,f_{\rm a}(\emph{\textbf{v}},z)$, at three different cuts, $z=0$, 2, and 10, corresponding to the central, intermediate, and boundary regions of the CS, respectively. The white arrows in panels (d)--(f) indicate the direction of the magnetic field at the corresponding cuts.}
\label{fig25}
\end{figure*}

\begin{figure*}[t]
\centering
\includegraphics[width=\textwidth,height=0.75\textheight,keepaspectratio]{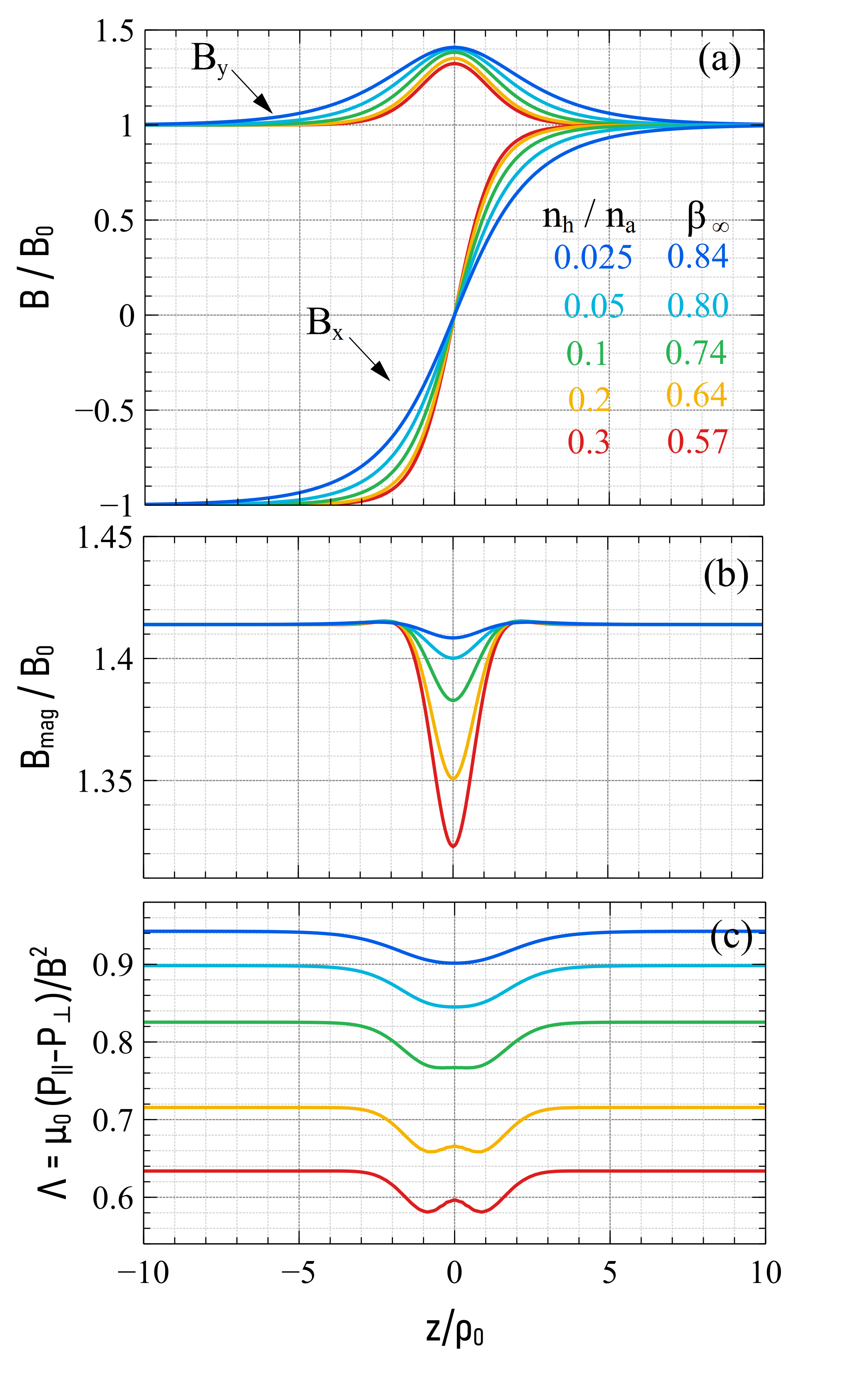}
\caption{CS models for different relative densities of the Harris population, $n_{\rm h}^{\rm o}/n_{\infty}$, with the other parameters fixed at $v_{\rm D}/v_{\rm T}=1$ and $\Delta \theta=90^{\circ}$: (a) magnetic field components $B_{x}$ and $B_{y}$; (b) magnetic field magnitude; and (c) $\Lambda=\mu_0 (P_{||}-P_{\perp})/B^{2}$. The converged values of the plasma beta $\beta_{\infty}$ at the CS boundaries are indicated in panel (a).}
\label{fig3}
\end{figure*}

\begin{figure*}[t]
\centering
\includegraphics[width=\textwidth]{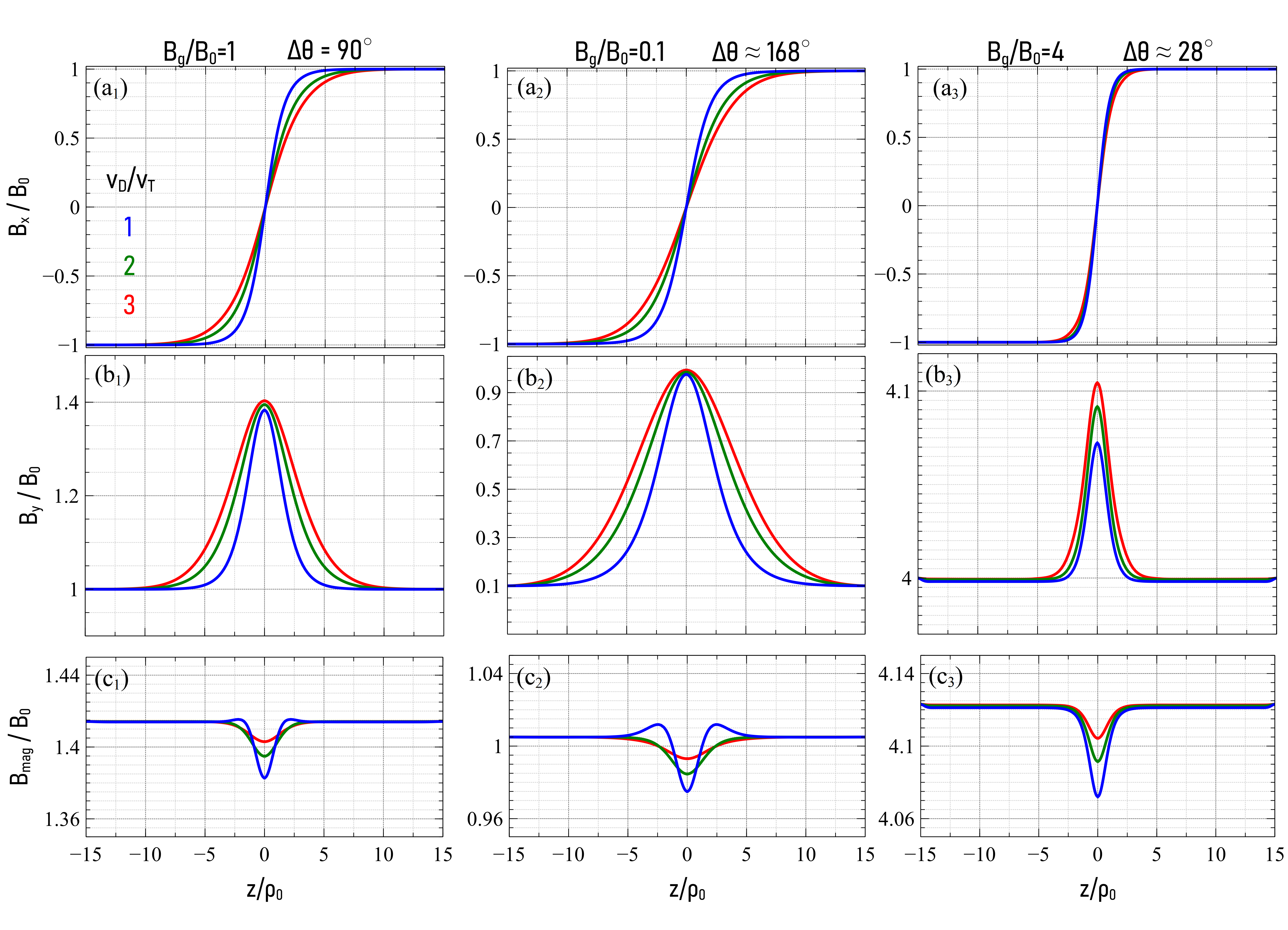}
\caption{CS models developed for a fixed density of the Harris population, $n_{\rm h}^{\rm o}/n_{\infty}=0.1$, but different values of the drift velocity $v_{\rm D}/v_{\rm T}$ and different shear angles $\Delta \theta$ or, equivalently, guide field values $B_{\rm g}/B_0$ at the CS boundaries. The upper and middle panels show the individual magnetic field components, while the bottom panels present the magnetic field magnitude.}
\label{fig4}
\end{figure*}

\begin{figure*}[t]
\centering
\includegraphics[width=\textwidth,height=0.75\textheight,keepaspectratio]{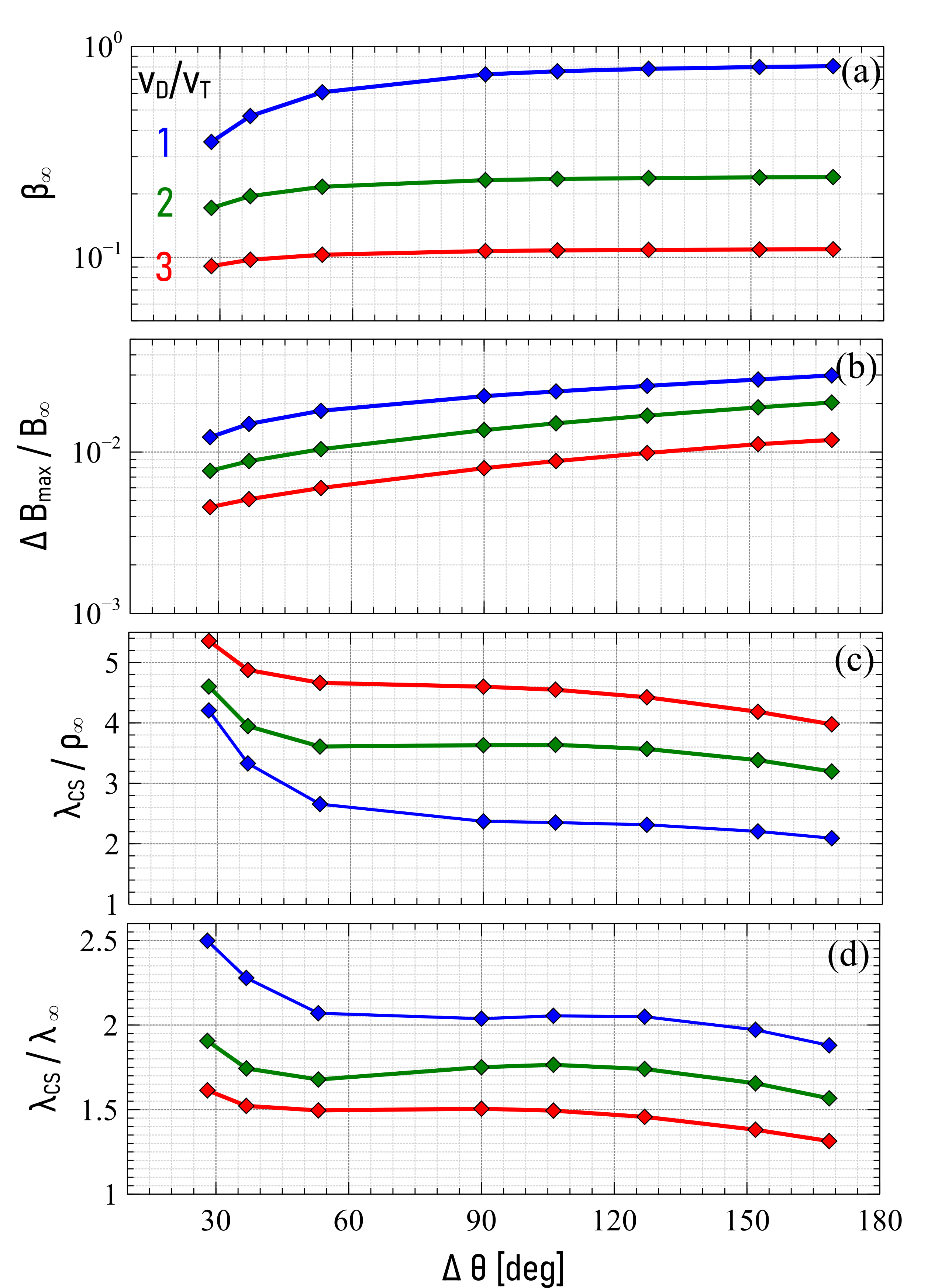}
\caption{The parameters of the CS models obtained or different values of the drift velocity $v_{\rm D}/v_{\rm T}$ and shear angle $\Delta\theta$: (a) the plasma beta $\beta_{\infty}$ at the CS boundaries; (b) the maximum relative variation in the magnetic field magnitude across the CS that is calculated as $\Delta B_{\max}/B_{\infty}=1-B(0)/B_{\infty}$, where $B(0)$ is the magnetic field magnitude at the CS center; (c,d) the CS thickness in units of the ion thermal gyroradius $\rho_{\infty}$ and ion inertial length $\lambda_{\infty}$, both computed at the CS boundaries.}
\label{fig5}
\end{figure*}

The developed models have three free parameters: the relative density of the Harris population $n_{\rm h}^{\rm o}/n_{\infty}$, the drift parameter $v_{\rm D}/v_{\rm T}$ of the quasi-adiabatic population, and the magnetic shear angle $\Delta \theta$. The plasma beta at the CS boundaries is determined by these parameters, $\beta_{\infty}=\beta_{\infty}(n_{\rm h}^{\rm o}/n_{\infty},v_{\rm D}/v_{\rm T},\Delta \theta)$. For the scanned range of $(n_{\rm h}^{\rm o}/n_{\infty},v_{\rm D}/v_{\rm T},\Delta \theta)$, we obtained models that describe characteristic features of CSs observed in the solar wind:
\begin{enumerate}
    \item In accordance with observations\citep{Vasko2021ApJ,Lotekar2022ApJ,Vasko2024JGRA}, the models describe nearly force-free CSs with practically uniform magnetic field magnitude and plasma density profiles across the CS (Figures \ref{fig25} and \ref{fig3}).
    \item In accordance with observations\citep{Shaikh2026ApJL,Shaikh26:pop}, the relative variation of the magnetic field magnitude across the CS increases with increasing plasma beta (Figure \ref{fig5}).
    \item In accordance with observations\citep{Vasko2021ApJ,Lotekar2022ApJ,Vasko2024JGRA}, the models describe kinetic-scale CSs whose thicknesses are comparable to the ion thermal gyroradius and ion inertial length (Figure \ref{fig5}). 
    \item In accordance with observations that revealed a scaling of $\lambda_{\rm CS}/\lambda_{\infty}\propto \beta_{\infty}^{ 0.2}$ (Refs. \onlinecite{Shaikh2026ApJL,Shaikh26:pop}), the thickness, expressed in units of the ion inertial length, tends to increase with ion beta (Figure \ref{fig5}).
    \item In accordance with observations\citep{Shaikh2026ApJL,Shaikh26:pop}, the models describe CSs spanning a broad range of magnetic shear angles and plasma beta values ($0.1\lesssim \beta_{\infty}\lesssim 1$).
\end{enumerate}
The last result is particularly valuable because all previous kinetic models of purely and partially force-free CSs have been restricted to a shear angle of precisely 180$^{\circ}$ and plasma beta values $\beta_{\infty}>1$ (Refs. \onlinecite{Allanson15:phpl,Allanson16:jpp,Kolotkov15:pop,Wilson18:jpp,Neukirch&Vasko20:apj,Boswell25:sop}). In the present analysis, we have explored only a limited range of model parameters to keep the analysis tractable. Extending this range could further broaden the ranges of CS thicknesses and plasma beta values covered by the models.

The present analysis is an important step toward developing kinetic models applicable to CSs in the solar wind, but several physical effects are still not included in the current formulation. First, as already discussed, the models neglect the contribution of electrons to the current density and assume that the electrons are cold. Both assumptions should be relaxed, since electron and ion temperatures in the solar wind are generally of the same order \citep{Wilson18:apjs}. Second, the developed models have zero Alfv\'{e}nicity because the jump   $\Delta \emph{\textbf{V}}$ in the ion bulk velocity across the CSs is zero. In contrast, solar wind CSs typically exhibit finite Alfv\'{e}nicity, with $\Delta \emph{\textbf{V}}\propto \Delta \emph{\textbf{B}}$ (Refs. \onlinecite{Paschmann2013SSRv,Artemyev19:grl,Artemyev19:jgr}). The zero Alfv\'{e}nicity in our models results from the specific boundary conditions, which correspond to identical counter-streaming ion populations (Figure \ref{fig25}). Developing models with finite Alfv\'{e}nicity will require considering non-identical counter-streaming populations. 

The developed models may also be useful for describing CSs in plasma environments other than the solar wind. Numerical simulations suggest that nearly force-free CSs, characterized by predominantly magnetic field-aligned current densities, should be typical of plasma turbulence in general \citep{Papini19,Azizabadi21:phpl,Jain2021ApJ}, making these models potentially valuable for a variety of turbulent plasma environments. Nearly force-free CSs have also been frequently observed in the magnetotails of Earth \citep{Vasko14:angeo_beams,Xu18:grl,Kamaletdinov24:jgr} and Jupiter \citep{Artemyev14:pss,Vargas25:jgr}, as well as at planetary magnetopauses \citep{Panov11:grl,Lukin20:jgr}. Such CSs have also been reported in laboratory experiments, where their formation has been attributed to compression driven by an external electric field \citep{Frank05:pop,Frank22:ppr}. Finally, an alternative approach to obtaining force-free equilibria is based on relaxation methods, in which an initially nonequilibrium configuration evolves toward an equilibrium state \citep{An23:apj,Yoon21:natcom,Yoon23:natcom}. This approach avoids the need to prescribe the functional form of the particle distribution function in the equilibrium, but sacrifices the flexibility offered by analytical models.

\begin{acknowledgments}
The work of  I.Y.V. and K.Y. was supported by NASA Heliophysics Guest Investigator grants No. 80NSSC25K7674 and 80NSSC25K7673. The work of V.K.  was supported the RSF project No. 24-12-00457. I.V. thanks A.V. Artemyev for reading and commenting on the manuscript.
\end{acknowledgments}

\section*{Data Availability Statement}

The data supporting the results reported in this study can be obtained from the corresponding author upon reasonable request.\\

\appendix\textbf{Appendix: Asymptotic Expansions}\\

In this Appendix, we present asymptotic expansions of the quasi-adiabatic invariant, the distribution function, and the current density in a magnetic field whose characteristic non-uniformity scale $L$, defined by Eq. (\ref{eq:non_uniform_scale}), substantially exceeds the particle gyroradius $\rho$. These derivations provide explicit forms of the asymptotic expansions given by Eqs. (\ref{eq:Iz_asymp}) and (\ref{eq:f_asymp}) and demonstrate the derivation of Eq. (\ref{eq:J_asymptotic}) for the current density.

\subsection{Quasi-adiabatic invariant}

The quasi-adiabatic invariant given by Eq. (\ref{eq:Iz_def}) can be written as follows:
\begin{eqnarray}
    I_{z}=\frac{m}{2\pi}\oint \sqrt{\emph{\textbf{v}}^2-\left[\emph{\textbf{u}}+\emph{\textbf{a}}(z)-\emph{\textbf{a}}(z')\right]^2}\,dz'
\end{eqnarray}
where $\emph{\textbf{a}}\equiv q\emph{\textbf{A}}/m$ is introduced for convenience, while $\emph{\textbf{v}}=\emph{\textbf{u}}+v_{z}\,\hat{\boldsymbol{z}}$ is the particle velocity vector. For any considered spatial coordinate $z$, the velocity vector $\emph{\textbf{u}}$ that lies in the CS plane can be decomposed into components parallel and perpendicular to the local magnetic field
\begin{eqnarray}
    \emph{\textbf{u}}=u_{||}\,\hat{\boldsymbol{b}}+u_{\perp}\,\hat{\boldsymbol{\tau}}
    \label{eq:a_u}
\end{eqnarray}
where $\hat{\boldsymbol{b}}=\emph{\textbf{B}}/B$ and $\hat{\boldsymbol{\tau}}=\hat{\boldsymbol{z}}\times\hat{\boldsymbol{b}}$ are unit vectors parallel and perpendicular to the local magnetic field.  The particle velocity perpendicular to the local magnetic field is $\boldsymbol{v}_{\perp}=v_{z}\,\hat{\boldsymbol{z}}+u_{\perp}\,\hat{\boldsymbol{\tau}}$, while the corresponding speed is $ v_{\perp}=(v_{z}^2+u_{\perp}^2)^{1/2}$.

The integration in Eq. (\ref{eq:Iz_def}) is performed along the closed particle trajectory, with the characteristic size of the integration region being of the order of $|z'-z|\lesssim \rho$. In the asymptotic limit $\rho/L\ll 1$, expanding $\emph{\textbf{a}}(z')-\emph{\textbf{a}}(z)$ in the small parameter yields:
\begin{eqnarray}
    \emph{\textbf{a}}(z')-\emph{\textbf{a}}(z)=\dot{\emph{\textbf{a}}}(z)\,(z'-z)+\ddot{\emph{\textbf{a}}}(z)\frac{(z'-z)^2}{2}+\mathcal{O}(\rho^2/L^2),
    \label{eq:a_expand}
\end{eqnarray}
where we have introduced a notation $\dot{\emph{\textbf{a}}}\equiv d{\emph{\textbf{a}}}/dz$. Taking into account that the magnetic field $\emph{\textbf{B}}=(-dA_{y}/dz,dA_{x}/dz)$ and $d{\emph{\textbf{A}}}/dz$ are perpendicular to each other, while $d^2{\emph{\textbf{A}}}/dz^2=-{\rm curl}\,\emph{\textbf{B}}$, vectors $\dot{\emph{\textbf{a}}}$ and $\ddot{\emph{\textbf{a}}}$ can be presented as follows
\begin{eqnarray}
   \dot{\emph{\textbf{a}}}= (qB/m)\,\hat{\boldsymbol{\tau}},\;\;\;\;\;\;\ddot{\emph{\textbf{a}}}=-(q/m)\,{\rm curl}\,\emph{\textbf{B}}
    \label{eq:A_curlB}
\end{eqnarray}
This asymptotic expansion allows us to derive the following expansion for the quasi-adiabatic invariant:
\begin{eqnarray}
    I_{z}=I_{z}^{(0)}+I_{z}^{(1)}+\mathcal{O}(\rho^2/L^2),
\end{eqnarray}
where $I_{z}^{(0)}$ and $I_{z}^{(1)}$  are the leading-order and first-order terms, respectively.

The leading-order term is obtained by retaining only the leading-order term in Eq. (\ref{eq:a_expand}):
\begin{eqnarray}
I_{z}^{(0)}=\frac{m}{2\pi}\oint \sqrt{\emph{\textbf{v}}^2-\left(\emph{\textbf{u}}-\dot{\emph{\textbf{a}}}\eta\right)^2},d\eta
\end{eqnarray}
where $\eta=z'-z$ is the new integration variable. This integral can be readily evaluated and, in agreement with Refs. \onlinecite{Sonnerup71:jgr} and \onlinecite{Buchner89}, yields the magnetic moment:
\begin{eqnarray}
    I_{z}^{(0)}=\frac{mv_{\perp}^2}{2\omega}\equiv \mu,
\end{eqnarray}
where $\omega=qB/m$ is the cyclotron angular frequency.

The first-order correction $I_{z}^{(1)}$ in the asymptotic expansion is also obtained directly, yielding
\begin{eqnarray}
    I_{z}^{(1)}=\frac{m}{4\pi}\oint \frac{\ddot{\boldsymbol{a}}(\boldsymbol{u}-\dot{\boldsymbol{a}}\eta)\eta^2}{\sqrt{\emph{\textbf{v}}^2-\left(\emph{\textbf{u}}-\dot{\emph{\textbf{a}}}\,\eta\right)^2}}d\eta
\end{eqnarray}
Carrying out the straightforward integrations over $\eta$ and substituting $\emph{\textbf{u}}=u_{||}\,\hat{\boldsymbol{b}}+u_{\perp}\,\hat{\boldsymbol{\tau}}$, we obtain
\begin{eqnarray}
    I_{z}^{(1)}=\frac{m}{2\omega^3}\left[u_{||}(u_{\perp}^2+v_{\perp}^2/2)\,\ddot{\boldsymbol{a}}\hat{\boldsymbol{b}}-u_{\perp}v_{\perp}^2\,\ddot{\boldsymbol{a}}\hat{\boldsymbol{\tau}}\right].
\end{eqnarray}
Taking into account that $\ddot{\boldsymbol{a}}$ can be expressed in terms of ${\rm curl}\,\boldsymbol{B}$ according to Eq. (\ref{eq:A_curlB}), we can write $I_{z}^{(1)}$ as follows
\begin{eqnarray}
    I_{z}^{(1)}=\frac{q}{2\omega^3}\left[u_{\perp}v_{\perp}^2\,({\rm curl}\,\boldsymbol{B})_{\perp}-u_{||}(u_{\perp}^2+v_{\perp}^2/2)\,({\rm curl}\,\boldsymbol{B})_{||}\right].
    \label{eq:A_Iz1}
\end{eqnarray}

\subsection{Distribution function and current density}

The distribution function is expanded to first order in the small parameter as follows:
\begin{eqnarray}
    f(H,I_{z})=f(H,\mu)+\left(\frac{\partial f}{\partial \mu}\right)_{H}\, I_{z}^{(1)}+\mathcal{O}(\rho^2/L^2)
\end{eqnarray}
Since the leading-order term is symmetric under the reflection $\boldsymbol{v}\rightarrow -\boldsymbol{v}$, only the first-order term contributes to the current density:
\begin{eqnarray}
    \boldsymbol{j}=q\int \boldsymbol{v}\left(\frac{\partial f}{\partial \mu}\right)_{H} I_{z}^{(1)}\,d^{3}\boldsymbol{v}
    \label{eq:A_jtot}
\end{eqnarray}
Both $I_{z}^{(1)}$ and $(\partial f/\partial \mu)_{H}$ are symmetric under the reflection $v_{z}\rightarrow -v_{z}$, implying that the current density lies in the CS plane and can be decomposed as $\boldsymbol{j}=j_{||}\,\hat{\boldsymbol{b}}+j_{\perp}\,\hat{\boldsymbol{\tau}}$. Substituting $\boldsymbol{u}=u_{||}\,\hat{\boldsymbol{b}}+u_{\perp}\,\hat{\boldsymbol{\tau}}$ and the explicit expression for $I_{z}^{(1)}$ into Eq. (\ref{eq:A_jtot}), we obtain expressions for the parallel and perpendicular components of the current density:
\begin{eqnarray}
    j_{||}&=&-\frac{q^2 ({\rm curl}\,\boldsymbol{B})_{||}}{2\omega^3}\int u_{||}^2 (u_{\perp}^2+v_{\perp}^2/2)\,\left(\frac{\partial f}{\partial \mu}\right)_{H}\,d^3{\boldsymbol{v}},\label{eq:A_Jpar}\\
    j_{\perp}&=&\frac{q^2 ({\rm curl}\,\boldsymbol{B})_{\perp}}{2\omega^3}\int u_{\perp}^2 \,v_{\perp}^2\,\left(\frac{\partial f}{\partial \mu}\right)_{H}\,d^3{\boldsymbol{v}}\label{eq:A_Jper}.
\end{eqnarray}

We first simplify the expression for the parallel component of the current density. Taking into account that the distribution function $f(H,\mu)$ depends on the velocities only through $u_{||}^2$ and $v_{\perp}^2$, the term $u_{\perp}^2$ in Eq. (\ref{eq:A_Jpar}) can be replaced by $v_{\perp}^2/2$:
\begin{eqnarray}
        j_{||}=-\frac{q^2 ({\rm curl}\,\boldsymbol{B})_{||}}{2\omega^3}\int u_{||}^2 v_{\perp}^2\,\left(\frac{\partial f}{\partial \mu}\right)_{H}\,d^3{\boldsymbol{v}},\label{eq:A_jpar}
\end{eqnarray}
The derivative $(\partial f/\partial \mu)_{H}$ can be expressed in terms of velocity derivatives:
\begin{eqnarray}
    \left(\frac{\partial f}{\partial\mu}\right)_{H}=\frac{\omega}{mv_{\perp}}\left(\frac{\partial f}{\partial v_{\perp}}\right)_{u_{||}}-\frac{\omega}{mu_{||}}\left(\frac{\partial f}{\partial u_{||}}\right)_{v_{\perp}}
    \label{eq:A_dfdmu}
\end{eqnarray}
Substituting this expression into Eq. (\ref{eq:A_Jpar}) and integrating by parts, we obtain
\begin{eqnarray}
    j_{||}=\frac{P_{||}-P_{\perp}}{B^2}\,({\rm curl}\,\boldsymbol{B})_{||}
    \label{eq:AA_Jpar}
\end{eqnarray}
where the parallel and perpendicular pressures are defined by Eqs. (\ref{eq:Press}).

To simplify the expression (\ref{eq:A_Jper}) we note that through its dependence on $\mu$, the distribution function $f(H,\mu)$ also depends on the magnetic field magnitude $B$. This allows obtaining the following relation:
\begin{eqnarray}
    \left(\frac{\partial f}{\partial B}\right)_{\boldsymbol{v}}=-\frac{\mu}{B}\left(\frac{\partial f}{\partial \mu}\right)_{H}.
\end{eqnarray}
Expressing $(\partial f/\partial \mu)_{H}$ through $(\partial f/\partial B)_{\boldsymbol{v}}$ and substituting the result into Eq. (\ref{eq:A_Jper}), we obtain
\begin{eqnarray}
       j_{\perp}=-\frac{({\rm curl}\,\boldsymbol{B})_{\perp}}{B}\int \frac{mv_{\perp}^2}{2}\ \left(\frac{\partial f}{\partial B}\right)_{\boldsymbol{v}}\,d^3{\boldsymbol{v}}
\end{eqnarray}
Using the definition (\ref{eq:Press}) of the perpendicular pressure $P_{\perp}$, this equation can be written as
\begin{eqnarray}
    j_{\perp}=-\frac{1}{B}\frac{\partial P_{\perp}}{\partial B}\,({\rm curl}\,\boldsymbol{B})_{\perp}
\end{eqnarray}

There is another equivalent expression for $j_{\perp}$, which we derive below. First, we establish an identity relating $P_{||}$ and $P_{\perp}$. Using the definition of $P_{||}$ given by Eq. (\ref{eq:Press}), we find that
\begin{eqnarray}
    \frac{\partial P_{||}}{\partial B}=-\frac{m^2}{2\omega B}\int u_{||}^2v_{\perp}^2\left(\frac{\partial f}{\partial \mu}\right)_{H}\,d^3\boldsymbol{v}
\end{eqnarray}
Substituting the expression for $(\partial f/\partial \mu)_{H}$ given by Eq. (\ref{eq:A_dfdmu}) and integrating by parts, we obtain the following identity:
\begin{eqnarray}
\frac{\partial P_{||}}{\partial B}=\frac{P_{||}-P_{\perp}}{B}
\label{eq:A_identity}
\end{eqnarray}
Using this identity, we find that
\begin{eqnarray}
    -\frac{1}{B}\frac{\partial P_{\perp}}{\partial B}=\frac{\partial }{\partial B}\left(\frac{P_{||}-P_{\perp}}{B}\right)
\end{eqnarray}
Therefore, the perpendicular current density can be expressed in the following form:
\begin{eqnarray}
    j_{\perp}=\frac{\partial }{\partial B}\left(\frac{P_{||}-P_{\perp}}{B}\right)\,({\rm curl}\,\boldsymbol{B})_{\perp}
    \label{eq:AA_Jper}
\end{eqnarray}
In summary, Eqs. (\ref{eq:AA_Jpar}) and (\ref{eq:AA_Jper}) complete the proof that, in the limit $\rho/L\ll 1$, the current density is indeed given by Eq. (\ref{eq:J_asymptotic}).

\newpage

\newpage

\clearpage


%

\end{document}